\pdfoutput=1
\documentclass[11pt,a4paper]{article}
\usepackage[T1]{fontenc}
\usepackage[utf8]{inputenc}
\usepackage{lmodern,microtype}
\usepackage[margin=26mm]{geometry}
\usepackage{amsmath,amssymb,amsthm,mathtools,bm,booktabs,array}
\usepackage{enumitem,needspace,xurl,graphicx,placeins}
\usepackage{cite}
\usepackage{xcolor}
\usepackage[hidelinks]{hyperref}

\setlist[enumerate]{leftmargin=*,itemsep=3pt,topsep=5pt}
\allowdisplaybreaks[2]

\newtheorem{theorem}{Theorem}[section]
\newtheorem{lemma}[theorem]{Lemma}
\newtheorem{proposition}[theorem]{Proposition}
\newtheorem{corollary}[theorem]{Corollary}
\theoremstyle{remark}

\newcommand{\C}{\mathbb C}\newcommand{\R}{\mathbb R}\newcommand{\N}{\mathbb N}
\newcommand{\Prob}{\mathbb P}\newcommand{\E}{\mathbb E}
\newcommand{\Tr}{\operatorname{Tr}}\newcommand{\id}{\mathrm{id}}
\newcommand{\Fock}{\mathcal F}\newcommand{\D}{\mathcal D}
\newcommand{\ket}[1]{\lvert #1\rangle}\newcommand{\bra}[1]{\langle #1\rvert}

\newcommand{\eps}{\varepsilon}
\newcommand{\cDF}{c_{\mathrm{dF}}}\newcommand{\epsDF}{\eps_{\mathrm{dF}}}
\newcommand{\epsA}{\eps_{\mathrm{amp}}}\newcommand{\epsPA}{\eps_{\mathrm{PA}}}

\newcommand{\epsred}{\varepsilon_{\mathrm{red}}}
\newcommand{\Deltafin}{\Delta_{\mathrm{fin}}}
\newcommand{\Mrec}{\mathsf M_{\mathrm{rec}}}
\DeclareMathOperator{\diag}{diag}\DeclareMathOperator{\Rea}{Re}\DeclareMathOperator{\Ima}{Im}

\numberwithin{equation}{section}

\hypersetup{
  pdftitle={Finite-key security of Gaussian-modulated CVQKD without active symmetrisation},
  pdfauthor={Anthony Leverrier}
}
\title{Finite-key security of Gaussian-modulated CVQKD\\without active symmetrisation}
\author{Anthony Leverrier\\[3pt]{\small\emph{Inria Paris, France}}}
\date{11 December 2026}

\usepackage[font=small,labelfont=bf]{caption}
\usepackage{tikz}
\usetikzlibrary{arrows.meta,positioning,calc}

\begin{document}
\maketitle
\begin{abstract}\label{rev:abstract}
We establish composable finite-key security against general attacks for
Gaussian-modulated continuous-variable quantum key distribution with
heterodyne detection, without active symmetrisation. The proof builds on
the Gaussian de Finetti theorem and a new operator inequality for
continuous-variable states that bounds Eve's information before classical
postprocessing. The security proof is formalised in Lean.
\end{abstract}

\section{Introduction}\label{sec:introduction}
Continuous-variable quantum key distribution (CVQKD) uses the quadratures
of light to establish a secret key between distant users. In
Gaussian-modulated coherent-state protocols, Alice encodes two Gaussian
random variables in the amplitude of a coherent state, and Bob measures
the received light by homodyne~\cite{GG02,GG03} or heterodyne~\cite{WLB04}
detection. These protocols combine a simple optical preparation with
coherent receivers of the kind used in classical communication. Heterodyne
detection is especially natural: it measures both quadratures without
switching between measurement bases.

The experimental development of CVQKD has made finite-key security a
practical concern. Gaussian-modulated systems have demonstrated key
generation with composable security against collective attacks~\cite{Jain22},
including recent high-rate transmission over fibre links extending to
100\,km~\cite{Wang25} (see Refs.~\cite{Pirandola20,Usenko26} for recent
reviews). Our goal here is to provide a full security analysis addressing
arbitrary joint (coherent) attacks on a finite block of signals. We work
in the composable security framework to ensure that the final key is
close to a shared uniform key independent of Eve, so it can be used
safely in subsequent cryptographic applications~\cite{PortmannRenner22,TL17}.

\subsection{Security proofs for continuous-variable protocols}
\label{sec:intro-background}
Asymptotic security proofs rely on the Devetak--Winter one-way
key-distillation rate~\cite{DW05}, which reduces the problem to
upper-bounding Eve's Holevo information. Gaussian optimality establishes
that, at a fixed covariance, this information is maximised by a Gaussian
state~\cite{NGA06,GPC06}.

For a finite block, the observed covariance fluctuates, and the security
analysis uses smooth min-entropy bounds in place of asymptotic entropy
rates. Privacy amplification then gives a lower bound on the number of
extractable secret bits~\cite[Sec.~5.6]{Renner05}. Against collective
attacks---in which Eve applies the same interaction independently to each
signal---a composable finite-key proof for coherent states and heterodyne
detection was given in Ref.~\cite{L15}. Placing parameter estimation after
reconciliation allowed the same data to be used for testing and key
extraction. Further refinements of composable finite-key rate bounds are
given in Ref.~\cite{PP24}.

A second issue is extending security against collective attacks to
arbitrary joint attacks on the entire block. Entropic uncertainty
relations give direct finite-key proofs against coherent attacks for
squeezed-state protocols with homodyne detection~\cite{Furrer12,Furrer14}.
Symmetry-based reductions instead relate general attacks to simpler
families of states. Infinite-dimensional de Finetti theorems~\cite{RC09}
and the use of energy tests with postselection~\cite{CKR09,LGRRC13}
established this route for continuous-variable systems. The Gaussian
de Finetti theorem exploits the stronger symmetry of the optical part of
the protocol under passive linear-optical transformations, which mix
modes while preserving their total energy~\cite{GD,SU}. It reduces the
analysis of general attacks to Gaussian product states and is the
starting point of our proof.

\subsection{Symmetry and classical postprocessing}
\label{sec:intro-symmetry}
Applying this security reduction to a practical protocol raises a
difficulty: the optical symmetry need not be preserved by classical
postprocessing, particularly reconciliation. The original security proof
therefore included an active symmetrisation step in which Alice and Bob
apply a common random rotation to their full measurement vectors~\cite{GD}.
Its quadratic computational and randomness cost in the block length makes
it prohibitively expensive for the large blocks ($n\sim 10^8$) used in
finite-key CVQKD.

The way around this difficulty is to bound Eve's information before
analysing the classical postprocessing that extracts the
key~\cite{Portmann17}. Earlier work adapted this approach to two-way
CVQKD~\cite{GDL19} and supplied a resource-efficient energy test without
active symmetrisation~\cite{Lupo21}, but left open a complete finite-key
analysis for the standard one-way heterodyne protocol.

\subsection{The present work}
\label{sec:intro-contribution}
We give a complete composable finite-key security proof for
Gaussian-modulated coherent-state QKD with heterodyne detection and
reverse reconciliation. The protocol is secure against arbitrary joint
attacks and requires neither active symmetrisation nor a covariant
postprocessing step. It uses finite-precision multidimensional
reconciliation~\cite{MD,JKL11}, finite public messages, and parameter
estimation after reconciliation.

Our proof combines the Gaussian de Finetti reduction with a new operator
inequality for continuous-variable states. The inequality controls Eve's
information before classical postprocessing while retaining Alice's
unrotated record, allowing us to analyse the actual reconciliation and
acceptance rules with explicit finite-size corrections. A further
ingredient is a global affine upper bound on the Gaussian Holevo
information obtained from a single quadratic statistic, which replaces
optimisation over a multidimensional confidence region. For $n=10^8$
signals over $10\,\mathrm{km}$ of standard fibre at security parameter
$10^{-10}$, the resulting bound retains roughly $88\%$ of the asymptotic
key rate, with the direct de Finetti penalty costing only
$\sim 10^{-6}$ bits per signal.

\label{rev:intro-lean}
An accompanying Lean development\footnote{\url{https://github.com/aleverrier/cvqkd}}
checks the finite-key security and correctness bounds of
Theorem~\ref{thm:security}. The formal proof includes continuous
measurement records and arbitrary separable quantum systems held by Eve.
It retains both parties' keys, the public transcript and all abort
branches. Appendix~\ref{app:formalisation} details the scope and
verification of the formalisation.

The remainder of the paper is organised as follows. Section~\ref{sec:protocol}
specifies the protocol, and Section~\ref{sec:statistics} develops the
optical symmetry and single-statistic affine Holevo bound.
Section~\ref{sec:security-rates} states our main finite-key security
theorem and numerical rates. Sections~\ref{sec:overview}
and~\ref{sec:proof-strategy} prove the theorem, Section~\ref{sec:discussion}
discusses open directions, and Appendices~\ref{app:holevo-score}--\ref{app:formalisation}
collect key technical derivations.

\section{The protocol}\label{sec:protocol}
We use ideal coherent-state preparation, ideal heterodyne detection and
an authenticated classical channel. All protocol parameters are fixed
before transmission. Appendices~\ref{app:holevo-score}--\ref{app:energy}
collect the score, reconciliation and reduction formulas.
All classical random choices below use trusted fresh randomness,
independent of the previously generated joint state, including Eve.

\subsection{Preparation and measurement}
\label{v024:02-protocol:s1}\label{rev:protocol-data}
Let $n$ be a positive multiple of four, so that the $2n$ real quadrature
values can be grouped into eight-dimensional blocks for multidimensional
reconciliation.
For a fixed modulation variance $V_A>0$, Alice independently draws complex
amplitudes $\alpha_i$, $i=1,\ldots,n$, with probability density
\begin{align}\label{eq:v024-02-protocol-01}
 p(\alpha_i)=\frac{2}{\pi V_A}e^{-2|\alpha_i|^2/V_A},
\end{align}
and sends the coherent states
$|\alpha_i\rangle$.
We also define the source parameter
$\lambda=\sqrt{V_A/(V_A+2)}\in(0,1)$.

Bob's heterodyne outcomes are $\beta_i$. By convention, the vacuum quadrature variance is one. The data used for classical processing are
\begin{align}\label{eq:records}
 X_i=\overline{\alpha_i}/\lambda,\qquad
 Y_i=\overline{\beta_i},\qquad X,Y\in\C^n.
\end{align}
A bar denotes complex conjugation, $\dagger$ the Hermitian adjoint, and
$\|X\|^2=\sum_{i=1}^n|X_i|^2$ the squared Euclidean norm.

The factor $1/\lambda$ puts Alice's record in heterodyne units. In the
equivalent entanglement-based description, her outcome $X_i$ prepares
the coherent state $|\lambda\overline{X_i}\rangle=|\alpha_i\rangle$
on the transmitted mode~\cite[Secs.~2.2--2.3]{GCWTG03}. Thus $X_i$ and
$\overline{Y_i}$ are the two parties' heterodyne outcomes on a bipartite
state, with $\E|X_i|^2=1+V_A/2$.
Conjugating Bob's outcome makes the optical symmetry used in the proof act
in the same way on both records, $(X,Y)\mapsto(UX,UY)$, with $U$ unitary
(Section~\ref{sec:statistics}).

We model $X$ and $Y$ as continuous-valued records, while all public
messages take values in finite alphabets.

\subsection{Reconciliation and Bob's message}
\label{v024:02-protocol:s2}\label{rev:block-norms}
Bob aborts if his empirical energy $e_B=\|Y\|^2/n$ exceeds a fixed
threshold $B_+>0$. Otherwise, he samples a uniform raw key
$Z\in\{0,1\}^{2n}$ independently of the optical data. For each
eight-dimensional real block of $Y$, multidimensional
reconciliation~\cite{MD,JKL11} constructs an orthogonal transformation
mapping its unit direction to the corner of the hypercube
$\{\pm 1/\sqrt{8}\}^8$ (inscribed in the unit sphere of $\R^8$) whose
sign pattern is given by the corresponding eight bits of $Z$. Bob
conveys these rotations and the block norms through a finite-valued
message $\Mrec$, using the quantisation specified in
Appendix~\ref{app:reconciliation}.

Fix integer lengths $m\ge0$ and $r\ge1$, and a binary parity-check matrix
$H\in\{0,1\}^{m\times2n}$. Bob computes the $m$-bit syndrome $S=HZ$
and an $r$-bit verification tag
$h_V^{\mathrm{ver}}(Z)$. The seed $V$ is independent of $X,Y,Z$ and
selects a hashing function from a two-universal family: for any two
distinct input strings, the collision probability over $V$ is at most
$2^{-r}$.
Bob sends these quantities together in a single message:
\begin{align}\label{eq:protocol-bob-message}
 \bigl(\Mrec,S,V,h_V^{\mathrm{ver}}(Z)\bigr).
\end{align}

\subsection{Decoding, testing and key extraction}
\label{v024:02-protocol:s4}\label{rev:reconstruction-purpose}
Alice's decoder takes $(X,\Mrec,S)$ and returns a candidate $\widehat Z$
or reports failure. If a candidate is returned, Alice uses it together
with $\Mrec$ to reconstruct an approximation $\widehat Y$ to Bob's data.

\label{v024:02-protocol:s3}\label{rev:protocol-moments}\label{rev:intervals}
She computes her empirical energy $e_A=\|X\|^2/n$ and tests a normalised
quadratic noise score
\begin{align}\label{eq:score}
 T(X,Y)=\frac{1}{n}\bigl(\|Y-aX\|^2+\delta\|X\|^2\bigr),
\end{align}
where $a\in\C$ is a linear-prediction coefficient and $\delta\ge0$ is an
energy penalty, both fixed before transmission
(Section~\ref{sec:gaussian-affine}). Because Bob sends only the quantised
message $\Mrec$, Alice evaluates a conservative upper estimate
$T_{\mathrm{up}}$ of $T(X,Y)$ from $X$, the reconciliation announcement
$\Mrec$ and the decoded candidate $\widehat Z$, defined in
Eq.~\eqref{eq:upper-score}. Its quantisation corrections guarantee
$T(X,Y)\le T_{\mathrm{up}}$ whenever Bob's energy check passes and the
decoded candidate is correct.

Alice accepts precisely
when decoding returned a candidate and
\begin{align}\label{eq:v024-02-protocol-15}
 h_V^{\mathrm{ver}}(\widehat Z)=h_V^{\mathrm{ver}}(Z),\qquad
 e_A\le A_+,\qquad T_{\mathrm{up}}\le\tau,
\end{align}
where $A_+>0$ and $\tau>0$ are two additional thresholds of the protocol. 
She sends a single acceptance or rejection symbol, with the same rejection
message for every failure.

\label{v024:02-protocol:s5}\label{rev:classical-postprocessing}
On acceptance, a fresh independent public seed $f$ selects a hashing
function $h_f:\{0,1\}^{2n}\to\{0,1\}^{\ell}$ from a two-universal
family, where the fixed integer $\ell\ge0$ is the final key length, and
the parties output
\begin{align}\label{eq:protocol-final-keys}
 K_A=h_f(\widehat Z),\qquad K_B=h_f(Z).
\end{align}
No privacy-amplification seed is announced on rejection.

\section{Optical symmetry and the Gaussian information bound}
\label{sec:statistics}

Before stating our main finite-key security theorem in
Section~\ref{sec:security-rates}, we analyse Gaussian product states,
which determine the asymptotic information bound at fixed
covariance~\cite{NGA06,GPC06} and enter the general-attack reduction.
Here we show how the single quadratic score~\eqref{eq:score} controls
Eve's Holevo information for every centred, circular Gaussian product state.
Sections~\ref{sec:overview} and~\ref{sec:proof-strategy} then prove the
full security theorem for arbitrary joint attacks.

\subsection{The invariant test}
\label{sec:optical-symmetry}
We carry out the security analysis in the equivalent entanglement-based
description of the protocol, with $n$ modes for Alice and $n$ for Bob,
denoted by $A,B$~\cite{GCWTG03}. For an $n\times n$ unitary
matrix $U\in U(n)$, consider passive interferometers that mix Alice's
modes according to $U$ and Bob's modes according to its complex
conjugate $\bar U$. Because Bob's heterodyne outcomes are conjugated in
our convention~\eqref{eq:records}, these transformations act on the
records as
\begin{align}\label{eq:optical-data-action}
 (X,Y)\longmapsto(UX,UY),\qquad U\in U(n).
\end{align}
These are virtual transformations used in the security analysis.
This action preserves the uncentred empirical moments
\begin{align}\label{eq:empirical}
 e_A=\frac{\|X\|^2}{n},\qquad e_B=\frac{\|Y\|^2}{n},\qquad
 e_{\mathrm{re}}+ie_{\mathrm{im}}=\frac{X^\dagger Y}{n},
\end{align}
and therefore leaves the protocol's score $T(X,Y)$ in~\eqref{eq:score}
invariant. Comparing $Y$ with a linear prediction $aX$ while penalising
Alice's energy by $\delta e_A$ yields an excess-noise proxy tailored to
bound Eve's Holevo information. The coefficients $a$ and $\delta$ are
chosen from a tangent bound at the intended operating point, as explained
in Section~\ref{sec:gaussian-affine}.

To interpret the score, consider a memoryless phase-insensitive Gaussian
channel with power transmittance $\eta_{\mathrm{ch}}$ and input-referred
excess quadrature noise $\xi$. Such a channel attenuates coherent amplitudes
by $\sqrt{\eta_{\mathrm{ch}}}$ and adds isotropic Gaussian noise.
The data obey $Y_i=\lambda\sqrt{\eta_{\mathrm{ch}}}\,X_i+N_i$, where
$N_i$ is centred Gaussian noise independent of $X_i$, with
$\E|N_i|^2=1+\eta_{\mathrm{ch}}\xi/2$. Since
$\E|X_i|^2=1+V_A/2$, the mean score is
\begin{align}\label{eq:gaussian-channel-score}
 \E T
 &=1+\frac{\eta_{\mathrm{ch}}\xi}{2}
 +\left(\delta+\left|a-\lambda\sqrt{\eta_{\mathrm{ch}}}\right|^2\right)
  \left(1+\frac{V_A}{2}\right).
\end{align}
For the matched prediction $a=\lambda\sqrt{\eta_{\mathrm{ch}}}$,
the energy-corrected score $T-\delta e_A$ has mean
$1+\eta_{\mathrm{ch}}\xi/2$, so it directly monitors excess noise.

The idealised passing event is defined as
\begin{align}\label{eq:main-score-event}
 \mathcal A=\{e_A\le A_+,\ e_B\le B_+,\ T(X,Y)\le\tau\},
\end{align}
for fixed thresholds $A_+>0$, $B_+>0$ and $\tau>0$. Both $T$ and
$\mathcal A$ are invariant under the common rotation $U$. Because
$T(X,Y)\le T_{\mathrm{up}}$ whenever Bob's energy check passes and
$\widehat Z=Z$ (Appendix~\ref{app:reconciliation}), every accepted run
with matching raw keys satisfies $T(X,Y)\le T_{\mathrm{up}}\le\tau$ and
therefore lies in $\mathcal A$. Section~\ref{sec:security-goal} uses this
inclusion to analyse the accepted key.

\subsection{Gaussian information}
\label{rev:gaussian-score}\label{sec:gaussian-model}\label{sec:gaussian-holevo}
We now analyse the auxiliary Gaussian product laws that appear in the
Gaussian de Finetti reduction of Section~\ref{sec:proof-strategy}.
Throughout Sections~\ref{sec:gaussian-model}--\ref{rev:score-event},
$X,Y$ denote auxiliary Gaussian records governed by these laws; the
actual protocol data need not be Gaussian or independent. We evaluate
the protocol's score $T$ and passing event $\mathcal A$ under these
Gaussian laws.

Under each auxiliary law, the pairs $(X_i,Y_i)$ are independent and
identically distributed, with a centred circular complex Gaussian
distribution. We write $\Prob_g$ and $\E_g$ for probability and expectation
under this law, and parameterise it by its second moments:
\begin{align}\label{eq:statistics-auxiliary-moments}
 s_A=\E_g|X_i|^2,\qquad s_B=\E_g|Y_i|^2,\qquad
 \zeta=\E_g(\overline{X_i}Y_i),\qquad
 g=(s_A,s_B,\Rea\zeta,\Ima\zeta).
\end{align}
Physicality restricts $g$ to the domain
\[
 \mathcal G=\left\{g\in\R^4:s_A,s_B\ge1,\quad
 s_As_B-|\zeta|^2\ge\max(s_A,s_B)\right\},
\]
which follows from the covariance-matrix uncertainty
condition~\cite[Eqs.~(17) and~(45)]{Weedbrook12} applied to the
$4\times4$ quadrature covariance~\eqref{eq:gaussian-physical-covariance}
(Appendix~\ref{app:confidence}). For each $g\in\mathcal G$, let
$\rho_{AB}(g)$ be the corresponding centred two-mode Gaussian state;
$\Prob_g$ is then obtained by heterodyne measurement of
$\rho_{AB}(g)^{\otimes n}$ in the convention~\eqref{eq:records}.

The proof requires estimates over the whole physical domain $\mathcal G$.
In particular, $s_A$ is not fixed to the source value $1+V_A/2$, because
the Gaussian de Finetti expansion decomposes the state over all $SU(2,2)$
Gaussian components without constraining Alice's marginal variance.
Section~\ref{rev:score-event} distinguishes the components statistically
compatible with the passing event $\mathcal A$, for which we bound Eve's
information, from the remaining components, for which we bound the
probability of passing.

Bob's record $Y$ under $\Prob_g$ has density $\gamma_{s_B}$ with respect
to Lebesgue measure on $\C^n$, where
\begin{align}\label{eq:v024-03-security-goal-04}
 \gamma_s(y)=\frac{e^{-\|y\|^2/s}}{(\pi s)^n},\qquad
 \gamma_s(Uy)=\gamma_s(y),
\end{align}
for $s>0$ and $y\in\C^n$; we use the same notation $\gamma_s$ in one
complex dimension. The rotational invariance of $\gamma_s$ will play a
key role after the Gaussian reduction.

Let $E_{\mathrm G}$ purify $\rho_{AB}(g)$, and write
$\rho^g_{E_{\mathrm G}}$ for Eve's reduced state and
$\rho^{g\mid y}_{E_{\mathrm G}}$ for her normalised conditional state
after Bob's outcome $y\in\C$. Writing $S$ for von Neumann entropy in
bits, Eve's Holevo information about this outcome is
\begin{align}\label{eq:main-holevo-entropy}
 \chi(g)=S(\rho^g_{E_{\mathrm G}})
  -\int_{\C}\gamma_{s_B}(y)S(\rho^{g\mid y}_{E_{\mathrm G}})\,dy,
 \qquad S(\rho)=-\Tr(\rho\log_2\rho).
\end{align}
For Gaussian states these entropies are determined by the covariance
matrix~\cite{Weedbrook12}; the explicit formula is collected in
Appendix~\ref{app:holevo-score}.
For $n$ copies the information is $n\chi(g)$.

\subsection{Bounding the information with one statistic}
\label{sec:gaussian-affine}
The mean of the test statistic is linear in the Gaussian moments:
\begin{align}\label{eq:statistics-score-mean}
 \mu_g=\E_gT
 =s_B+|a|^2s_A-2\Rea(\bar a\zeta)+\delta s_A.
\end{align}
We choose the score coefficients and a real constant $c$ from a global
affine upper bound on $\chi$.

\begin{proposition}[Global affine Holevo bound]\label{prop:main-affine-holevo}
Because $\chi$ is concave on the convex domain $\mathcal G$, its tangent
at any interior point $g_*\in\mathcal G$ is a valid upper bound throughout
$\mathcal G$. Specifically, the value and
gradient of $\chi$ at $g_*$ explicitly determine $c\in\R$,
$\kappa_{\mathrm H}>0$, $a\in\C$ and $\delta\ge0$ such that the mean
score $\mu_g=s_B+|a|^2s_A-2\Rea(\bar a\zeta)+\delta s_A$ satisfies
\begin{align}\label{eq:main-affine-bound}
 \chi(g)\le c+\kappa_{\mathrm H}\mu_g\qquad(g\in\mathcal G).
\end{align}
\end{proposition}

\begin{figure}[!htbp]
\centering
\includegraphics[width=\linewidth]{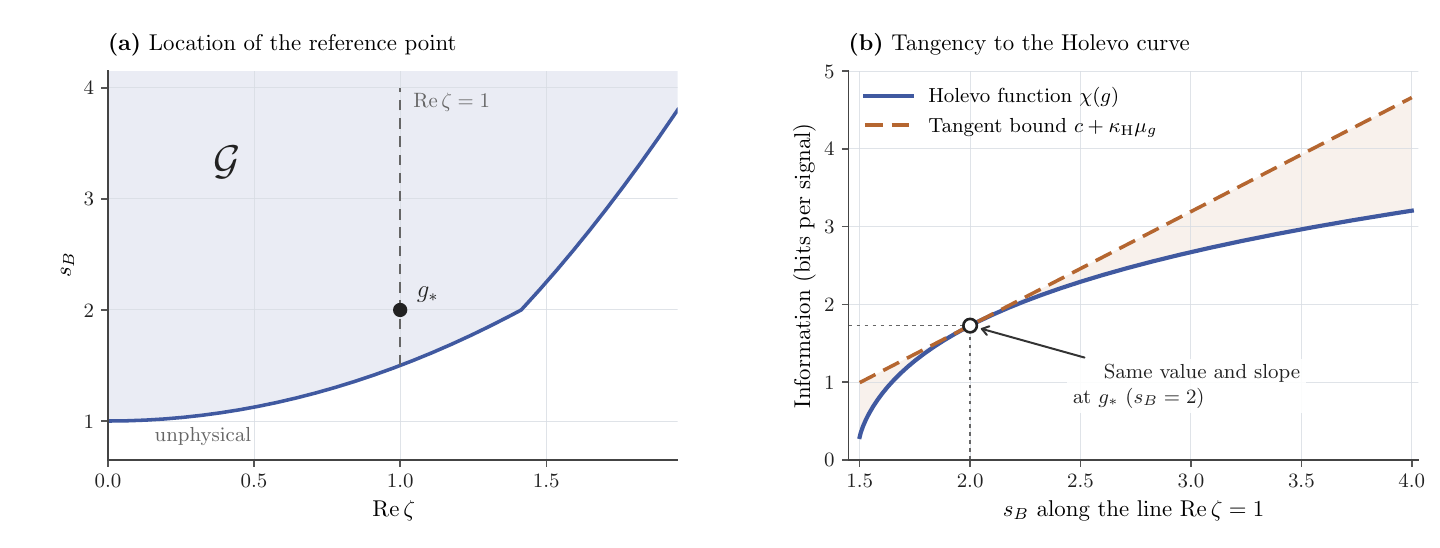}
\caption{\textbf{Geometry of the affine Holevo bound.}
Panel (a) shows a slice of $\mathcal G$ with $s_A=2$ and $\Ima\zeta=0$;
the dashed line fixes $\Rea\zeta=1$.
Panel (b) shows the Holevo function (solid curve) and its tangent upper
bound (dashed line) along this line. The circled point marks their
common value $\chi(g_*)=c+\kappa_{\mathrm H}\mu_{g_*}$ at $s_B=2$,
where their slopes also agree.}
\label{fig:affine-holevo}
\end{figure}

Figure~\ref{fig:affine-holevo}(a) shows the reference point $g_*$
inside a slice of the physical domain.
Figure~\ref{fig:affine-holevo}(b) plots $\chi$ and its tangent along
the selected line: at $s_B=2$, corresponding to $g_*=(2,2,1,0)$,
they have the same value and slope.

Appendix~\ref{app:holevo-score} proves the result and gives the coefficients,
including their finite-precision rounding. Choosing $g_*$ near the
intended operating point tailors the affine bound to the expected channel.
Replacing multi-parameter covariance estimation and optimisation of $\chi$
over a confidence region with the concentration of a single statistic
avoids union bounds across separate moment estimates and directly reduces
the parameter-estimation finite-size penalty, which is the main source of
key-rate decrease in the finite-block regime (Table~\ref{tab:loss-budget}).

\subsection{Parameter estimation}
\label{rev:score-event}
For a Gaussian product state, concentration of the score bounds the
probability of passing when its mean exceeds the threshold.
For $0<u<n/2$, define
\begin{align}\label{eq:statistics-compatible-region}
 \kappa_-(u)=1-\sqrt{2u/n},\qquad
 \Gamma=\{g\in\mathcal G:\mu_g\le\tau/\kappa_-(u)\},
\end{align}
and choose
\begin{align}\label{eq:main-holevo-cap}
 \bar\chi\ge c+\frac{\kappa_{\mathrm H}\tau}{\kappa_-(u)}.
\end{align}
The affine bound and the concentration estimate of
Appendix~\ref{app:concentration} give
\begin{align}\label{eq:main-component-dichotomy}
 g\in\Gamma\ \Longrightarrow\ \chi(g)\le\bar\chi,
 \qquad
 g\notin\Gamma\ \Longrightarrow\ \Prob_g(\mathcal A)\le e^{-u}.
\end{align}
These are the two Gaussian estimates needed by the security proof:
inside $\Gamma$ Eve's information is bounded; outside it, passing is
unlikely. Increasing $u$ reduces that probability at the price of a
larger $\bar\chi$.

\section{Main result and numerical key rates}\label{sec:security-rates}

\subsection{Security criterion and finite-key theorem}
\label{sec:theorem}\label{rev:security-goal}\label{v024:03-theorem:s2}\label{v024:security-theorem}

Let $K_A,K_B$ be the final $\ell$-bit keys and let $Q$ contain Eve and
the complete public transcript, including the privacy-amplification seed.
Write $\mathsf{acc}$ for the event that the protocol accepts and Alice
and Bob output their final keys. The accepted state
$\rho_{K_AK_BQ}^{\mathrm{acc}}$ is the unnormalised restriction to this
event and has trace $\Prob(\mathsf{acc})$. Its ideal version replaces the
keys by a uniform matching pair $\tau_{K_AK_B}^{\mathrm{ideal}}$,
independent of $Q$, while preserving the actual marginal on $Q$; abort
outputs are copied unchanged.

Write $\|A\|_1=\Tr\sqrt{A^\dagger A}$ for the trace norm. For a target
security error $\eps>0$, correctness and secrecy are jointly expressed
by~\cite{PortmannRenner22,TL17}
\begin{align}\label{eq:security-criterion}
 \frac12\bigl\|\rho_{K_AK_BQ}^{\mathrm{acc}}
 -\tau_{K_AK_B}^{\mathrm{ideal}}\otimes\rho_Q^{\mathrm{acc}}\bigr\|_1
 \le\eps.
\end{align}

For a smoothing parameter $t>0$ and a score-tail parameter $0<u<n/2$, our
security reduction contributes a key-length correction $\Deltafin$ and an
approximation error $\epsred$:
\begin{align}\label{eq:main-penalties}
 \begin{aligned}
 \Deltafin&=\underbrace{\frac{(2+\sqrt2)\sqrt{nt}+t}{\ln2}}
                  _{\displaystyle\Delta_{\mathrm{th}}}
                   +\log_2\cDF,\\
 \epsred&=2\sqrt q+2\sqrt{\cDF\max\{2e^{-t},e^{-u}\}}.
 \end{aligned}
\end{align}
Here $q$ is the energy-cutoff tail and $\cDF$ is the Gaussian reduction
coefficient; Appendix~\ref{app:constants} specifies them and the
admissible reduction parameters.

\Needspace{16\baselineskip}
\begin{theorem}[Finite-key security]\label{thm:security}
For the protocol of Section~\ref{sec:protocol} and the Holevo cap
$\bar\chi$ of~\eqref{eq:main-holevo-cap}---with score parameters
$(a,\delta)$ and cap constants $(c,\kappa_{\mathrm H})$ coming from the
same affine Holevo bound~\eqref{eq:main-affine-bound}---admissible reduction
parameters as in Appendix~\ref{app:constants}, and $0<\epsPA<1$, an
$\ell$-bit key satisfying
\begin{align}\label{eq:key-length-compact}
 \ell\le2n-n\bar\chi-m-r-\Deltafin-2\log_2(1/\epsPA)
\end{align}
satisfies, against every allowed joint attack,
\begin{align}\label{eq:security-compact}
 \frac12\bigl\|\rho_{K_AK_BQ}^{\mathrm{acc}}
              -\tau_{K_AK_B}^{\mathrm{ideal}}\otimes\rho_Q^{\mathrm{acc}}\bigr\|_1
 \le\epsred+2^{-r}+\epsPA/2.
\end{align}
The probability of acceptance with unequal final keys is at most $2^{-r}$.
\end{theorem}

The bound subtracts Eve's Gaussian information, public leakage and the
finite-size corrections from the $2n$ raw bits. Under the scaling of
Appendix~\ref{app:scaling}, $\Deltafin=O(\sqrt{n\log n})$, so its cost
per signal vanishes asymptotically. Sections~\ref{sec:overview}
and~\ref{sec:proof-strategy} prove Theorem~\ref{thm:security} for the
complete prepare-and-measure output (via source
replacement~\cite{GCWTG03}), using the technical ingredients derived in
Appendices~\ref{app:holevo-score}--\ref{app:concentration}.

\subsection{Numerical illustrations}\label{sec:numerics}
We use a fibre-channel model with attenuation $0.2$ dB/km, modulation
variance $V_A=2$ in shot-noise units, excess noise $\xi$ referred to the
channel input, and security parameter $10^{-10}$. The assumed net
reconciliation efficiency is $\beta_{\mathrm{net}}=0.90$ relative to the
eight-dimensional reconciliation channel~\cite{MD,JKL11}, including
finite-announcement and coding losses. Appendix~\ref{app:numerical-methods}
gives the model and parameter choices. Rates are per signal in an
accepted block.

\begin{figure}[!htbp]
\centering
\includegraphics[clip,width=0.64\linewidth]{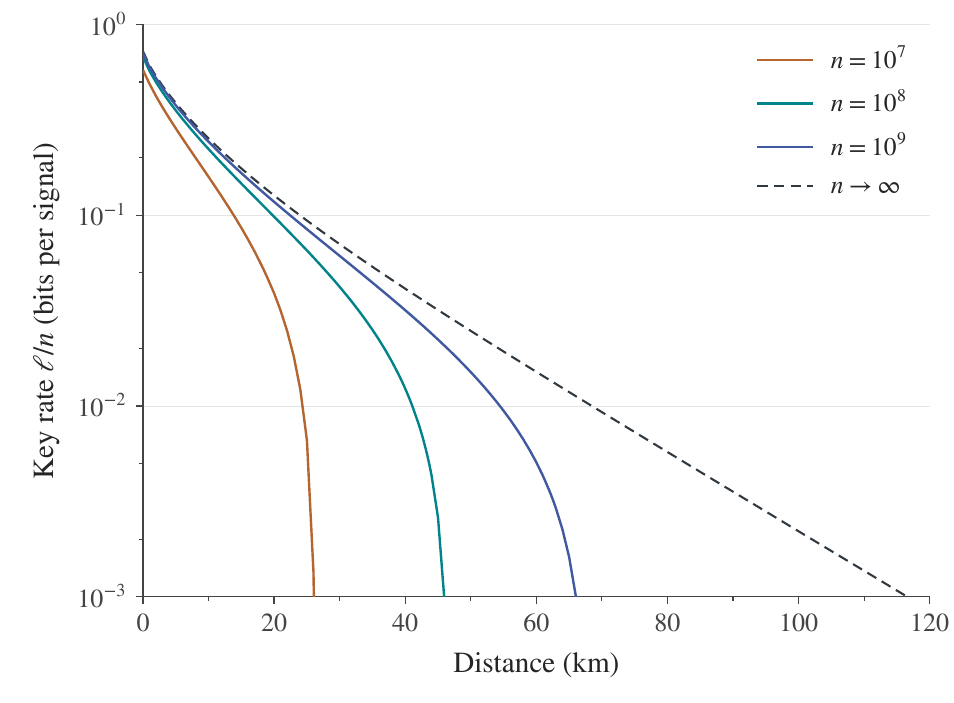}
\caption{\textbf{Block-length dependence.} Secret-key rate bound $\ell/n$
for $n=10^7,10^8,10^9$ and the asymptotic reference. The design uses
$V_A=2$, input-referred excess noise $\xi=0.01$, attenuation $0.2$ dB/km,
and assumed net reconciliation efficiency $\beta_{\mathrm{net}}=0.90$.
Finite-key curves use security parameter $10^{-10}$. Rates are per signal
in an accepted block; only positive bounds are shown on the logarithmic axis.}
\label{fig:rate-distance}
\end{figure}

\begin{figure}[!htbp]
\centering
\includegraphics[clip,width=0.64\linewidth]{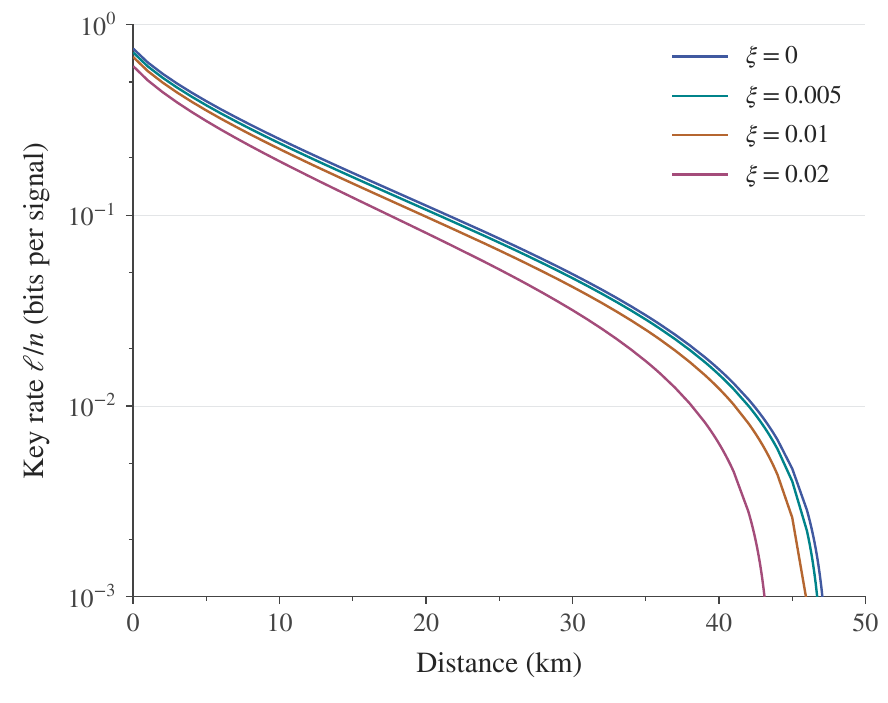}
\caption{\textbf{Excess-noise dependence.} Secret-key rate bound $\ell/n$
at $n=10^8$ for input-referred excess noise $\xi=0,0.005,0.01,0.02$.
The remaining design assumptions and rate conventions are those of
Fig.~\ref{fig:rate-distance}.}
\label{fig:rate-noise}
\end{figure}

Figures~\ref{fig:rate-distance} and~\ref{fig:rate-noise} show the effects
of block length and excess noise. Larger blocks reduce the finite-size
costs; increasing noise lowers the rate and its range. At every plotted
operating point, the parameter-estimation thresholds keep the honest
statistical rejection probability below $10^{-6}$ before decoder failure
(Appendix~\ref{app:numerical-methods}). The asymptotic reference uses
the same optical and reconciliation model.

\FloatBarrier
\subsection{Key-rate budget}\label{sec:loss-budget}

Table~\ref{tab:loss-budget} compares the asymptotic reference with the
finite-block rate at $10$ km for $n=10^8$ and $\xi=0.01$, with the same
assumptions as the figures. It separates the Holevo information at the
design covariance, $\chi(g_0)$, from the additional cost of its confidence
bound, $\bar\chi-\chi(g_0)$.
The calculation uses the explicit upper bound $C\ge\cDF$ on the
Gaussian reduction coefficient from~\eqref{eq:curve-tail-bounds}.

\begin{table}[!htbp]
\centering
\caption{\textbf{Key-rate budget at $10$ km.} Contributions in bits per
signal for the asymptotic reference and a block of $n=10^8$ signals,
with $V_A=2$, $\xi=0.01$ and $\beta_{\mathrm{net}}=0.90$.
The finite-block calculation uses security parameter $10^{-10}$.
Negative entries are deductions from the raw-key rate.}
\label{tab:loss-budget}
\begin{tabular}{@{}p{0.62\linewidth}rr@{}}
\toprule
Contribution & Asymptotic & $n=10^8$\\
\midrule
Raw-key target & $2$ & $2$\\
Syndrome leakage & $-1.40$ & $-1.40$\\
Holevo information at the design covariance, $\chi(g_0)$ & $-0.347$ & $-0.347$\\
Inflation of the Holevo bound, $\bar\chi-\chi(g_0)$ & --- & $-0.0252$\\
Gaussian smoothing & --- & $-5.46\times10^{-3}$\\
de Finetti reduction & --- & $-1.06\times10^{-6}$\\
Verification tag & --- & $-3.60\times10^{-7}$\\
Privacy amplification & --- & $-6.84\times10^{-7}$\\
\midrule
\textbf{Secret-key rate} & $\mathbf{0.253}$ & $\mathbf{0.222}$\\
\bottomrule
\end{tabular}
\end{table}

The finite-block rate retains about $88\%$ of the asymptotic reference.
The largest additional loss comes from replacing the Holevo information
at the design covariance by its confidence bound ($0.0252$ bits per
signal), followed by Gaussian smoothing ($5.46\times10^{-3}$ bits per
signal). By contrast, the de Finetti reduction, verification tag and
privacy-amplification penalties are all of order $10^{-6}$ bits per
signal or smaller.
\FloatBarrier

\section{From a Gaussian reference to the final key}
\label{sec:overview}\label{sec:security-goal}

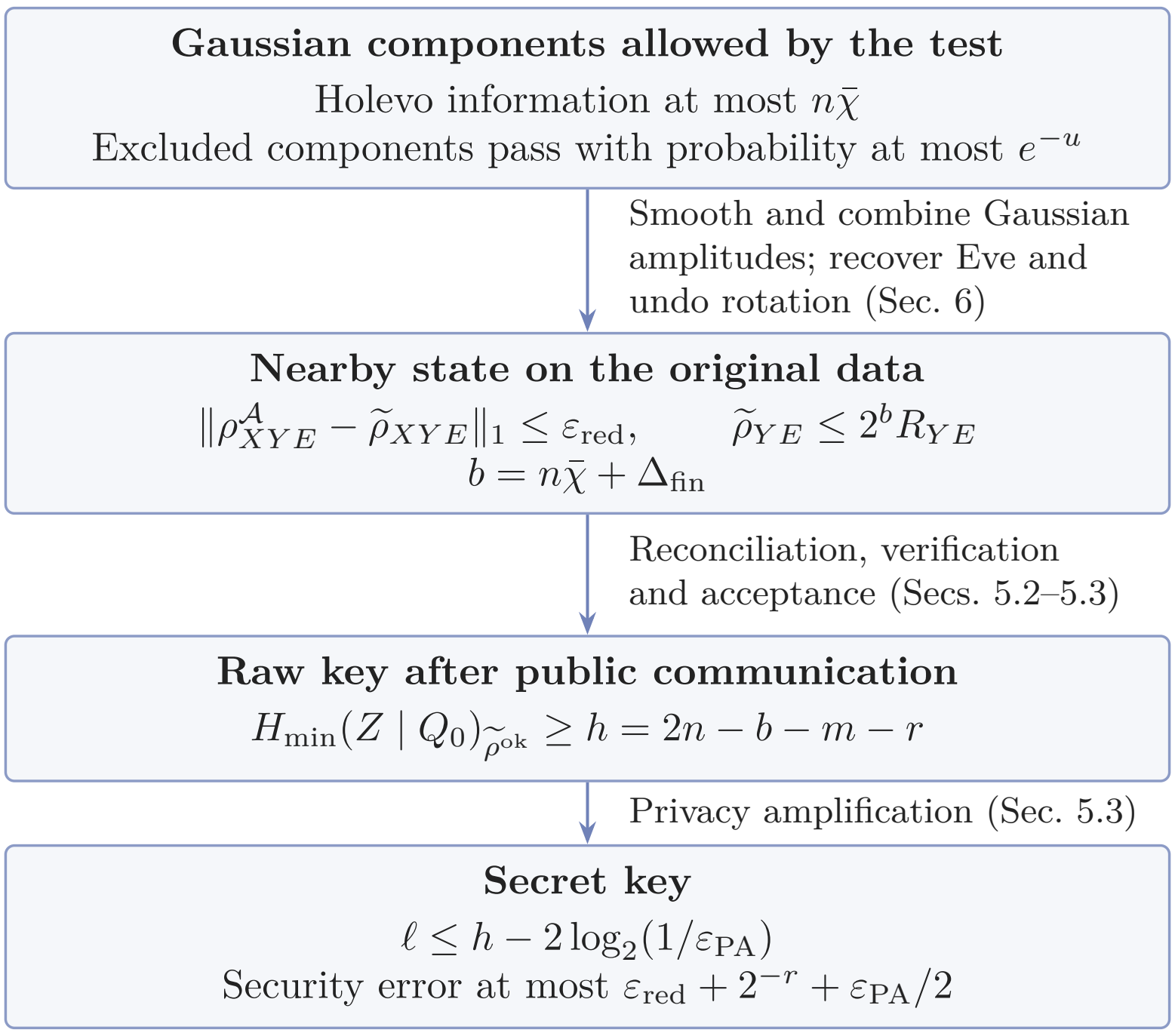
\begin{figure}[!ht]
\centering
\definecolor{diagblue}{RGB}{64,89,160}
\definecolor{diagink}{RGB}{34,34,34}
\begin{tikzpicture}[
  box/.style={draw=diagblue!60,fill=diagblue!5,rounded corners=2.2pt,
    line width=.65pt,inner sep=5pt,align=center,font=\small,
    minimum width=102mm,text=diagink},
  link/.style={-{Stealth[length=2mm,width=1.5mm]},draw=diagblue!75,
    line width=.75pt},
  edge text/.style={anchor=west,align=flush left,text width=46.5mm,
    font=\footnotesize,text=diagink,inner sep=0pt}
]
\node[box] (a) at (0,0) {
  \textbf{Gaussian components allowed by the test}\\[2pt]
  Holevo information at most $n\bar\chi$\\
  Excluded components pass with probability at most $e^{-u}$};
\node[box] (b) at (0,-2.85) {
  \textbf{Nearby state on the original data}\\[2pt]
  $\|\rho_{XYE}^{\mathcal A}-\widetilde\rho_{XYE}\|_1\le\epsred$,
  \qquad $\widetilde\rho_{YE}\le2^bR_{YE}$\\
  $b=n\bar\chi+\Deltafin$};
\node[box] (c) at (0,-5.35) {
  \textbf{Raw key after public communication}\\[2pt]
  $H_{\min}(Z\mid Q_0)_{\widetilde\rho^{\mathrm{ok}}}\ge h=2n-b-m-r$};
\node[box] (d) at (0,-7.35) {
  \textbf{Secret key}\\[2pt]
  $\ell\le h-2\log_2(1/\epsPA)$\\
  Security error at most $\epsred+2^{-r}+\epsPA/2$};

\draw[link] (a.south) -- (b.north)
  node[midway,right=3.5mm,edge text] {Smooth and combine Gaussian\\
    amplitudes; recover Eve and\\undo rotation (Sec.~\ref{sec:proof-strategy})};
\draw[link] (b.south) -- (c.north)
  node[midway,right=3.5mm,edge text] {Reconciliation, verification\\and acceptance (Secs.~\ref{v024:03-security-goal:s2}--\ref{v024:03-security-goal:s4})};
\draw[link] (c.south) -- (d.north)
  node[midway,right=3.5mm,edge text] {Privacy amplification (Sec.~\ref{v024:03-security-goal:s4})};
\end{tikzpicture}
\caption{\textbf{From Gaussian information to a secret key.}
The Gaussian amplitudes are combined coherently. Their operator bound
uses a mixture of Gaussian product references, as in
Proposition~\ref{prop:main-continuous-record}. Applying the protocol's
classical processing to the same auxiliary state gives the min-entropy
bound~\eqref{eq:entropy-target-min} and the key-length
condition~\eqref{eq:security-hashing-length}.}
\label{fig:proof-overview}
\end{figure}

Figure~\ref{fig:proof-overview} summarises the proof of
Theorem~\ref{thm:security}. Privacy amplification produces a secret key
when the raw key has enough min-entropy given Eve and the public
messages. We establish this min-entropy bound for a nearby state
$\widetilde\rho$ and use its trace-norm distance from the actual state to
control the security error. This section reduces Theorem~\ref{thm:security}
to a single continuous-variable operator inequality before classical
postprocessing (Proposition~\ref{prop:main-continuous-record}), which is
proved in Section~\ref{sec:proof-strategy}. Throughout, a tilde marks
states obtained from this auxiliary approximation, including after
classical processing.

\subsection{Acceptance events and correctness}
\label{v024:03-security-goal:s1}

We separate accepted runs according to whether the raw keys
agree, writing $\mathsf{ok}=\mathsf{acc}\cap\{\widehat Z=Z\}$.
The event
$\mathcal A=\{e_A\le A_+,\ e_B\le B_+,\ T(X,Y)\le\tau\}$
from~\eqref{eq:main-score-event} depends only on the optical data
and is the event used in the security reduction.
The reconstruction guarantee implies
$\mathsf{ok}\subseteq\mathcal A$; see~\eqref{eq:good-acceptance}.
The event $\mathcal A$ can also contain runs in which
reconciliation fails and the protocol aborts.

On $\mathsf{acc}\setminus\mathsf{ok}$, the distinct raw
strings $Z$ and $\widehat Z$ have identical verification tags:
$h_V^{\mathrm{ver}}(Z)=h_V^{\mathrm{ver}}(\widehat Z)$.
Because the decoder does not use the verification seed $V$, the
two-universal collision bound gives
$\Prob(\mathsf{acc}\setminus\mathsf{ok})\le2^{-r}$~\cite[Theorem~2 and Sec.~6.1]{TL17},
establishing the correctness claim in Theorem~\ref{thm:security}.

It therefore suffices to bound Eve's information for the unnormalised
measured state restricted to $\mathcal A$, which retains all blocks with
$(X,Y)\in\mathcal A$ and sets all others to zero. Because
$\mathsf{ok}\subseteq\mathcal A$, no run in $\mathsf{ok}$ is lost:
applying the protocol's classical processing and restricting to
$\mathsf{ok}$ reproduces the matching-key part of the actual accepted
output, while the remaining accepted runs contribute at most $2^{-r}$ to
the security error.

\Needspace{10\baselineskip}
\subsection{A Gaussian reference before reconciliation}
\label{v024:03-security-goal:s2}\label{sec:operator-goal}\label{rev:intro-density}
Let $X,Y$ denote the actual protocol records and $E$ Eve's
quantum system, distinct from the auxiliary Gaussian purification
$E_{\mathrm G}$ of Section~\ref{sec:gaussian-model}.
Write $\rho_{XYE}^{\mathcal A}$ for the measured optical state restricted
to $\mathcal A$.
The approximation must retain Alice's data $X$, since her
decoding and acceptance decisions depend on it.
Because the protocol uses reverse reconciliation, we seek an operator
bound on Bob's data $Y$ and Eve's system $E$, as stated
in~\eqref{eq:main-reference-domination} below.

The following proposition is the link between the optical proof and
classical postprocessing.
The quantity $b=n\bar\chi+\Deltafin$ is the Gaussian
information bound plus its finite-size correction, and $\epsred$ bounds
the trace-norm distance between the actual and auxiliary states, with
$\Deltafin$ and $\epsred$ given in~\eqref{eq:main-penalties}.

\begin{proposition}[Approximation with a Gaussian reference]
\label{prop:main-continuous-record}
Under the score and reduction-parameter assumptions of
Section~\ref{sec:statistics} and Appendix~\ref{app:constants}, every allowed joint attack admits
subnormalised states $\widetilde\rho_{XYE}$ and $R_{YE}$ such that
\label{rev:operator-bound}
\begin{subequations}\label{eq:v024-03-security-goal-05}
\begin{align}
 \|\rho_{XYE}^{\mathcal A}-\widetilde\rho_{XYE}\|_1
    &\le\epsred,\label{eq:main-full-record}\\
 \widetilde\rho_{YE}&\le2^bR_{YE}.
                   \label{eq:main-reference-domination}
\end{align}
\end{subequations}
The reference $R_{YE}$ is a mixture of products of isotropic Gaussian
laws on $Y$ and subnormalised states on $E$.
It can be written as
\[
 R_{YE}=\int\gamma_{s_\Lambda,Y}\otimes\sigma'_{\Lambda,E}\,
              \mathrm d\nu(\Lambda).
\]
Here $\nu$ is a probability measure over Gaussian components (chosen as
the truncated frame measure $\nu_\eta$ in Section~\ref{sec:proof-strategy}),
$\gamma_{s_\Lambda,Y}$ is the classical state with isotropic Gaussian
density~\eqref{eq:v024-03-security-goal-04} and width $s_\Lambda>0$,
and $\sigma'_{\Lambda,E}$ is a subnormalised state on Eve's system.
The common label $\Lambda$ allows the Gaussian width to be
correlated with Eve.
\end{proposition}

Equation~\eqref{eq:main-full-record} allows us to prove
security for $\widetilde\rho$ and then transfer the result to the actual
output with an additional error of at most $\epsred$.
The factor $2^b$ in
\eqref{eq:main-reference-domination} gives a loss of at most $b$ bits
when bounding the min-entropy of $Z$ given $\Mrec$ and Eve;
the syndrome and verification tag incur separate leakage costs.

\label{v024:03-security-goal:s3}\label{rev:operator-meaning}\label{rev:radial-reference}
For a subnormalised classical--quantum state $\omega_{ZQ}$ on a finite
classical register $Z$ and quantum side information $Q$, we use the
conditional min-entropy
\[
 H_{\min}(Z\mid Q)_\omega
 =-\log_2\inf\{\Tr\sigma_Q:\ \sigma_Q\ge0,\quad
                    \omega_{ZQ}\le I_Z\otimes\sigma_Q\},
\]
where $I_Z$ is the identity and $\sigma_Q$ ranges over positive trace-class
operators.

\begin{figure}[!htbp]
\centering
\definecolor{diagblue}{RGB}{64,89,160}
\definecolor{diagsienna}{RGB}{181,102,48}
\definecolor{diagink}{RGB}{34,34,34}
\begin{tikzpicture}[
  x=1mm,y=1mm,
  every node/.style={text=diagink},
  state/.style={draw=diagblue!60,fill=diagblue!5,rounded corners=1.4mm,
    line width=.65pt,minimum width=52mm,minimum height=8mm,
    inner sep=1.6mm,align=center,font=\small},
  proofstate/.style={draw=diagsienna!70,fill=diagsienna!6,dashed,rounded corners=1.4mm,
    line width=.65pt,minimum width=52mm,minimum height=8mm,
    inner sep=1.6mm,align=center,font=\small},
  operation/.style={anchor=west,align=flush left,text width=95mm,
    font=\footnotesize,inner sep=0pt},
  flow/.style={-{Stealth[length=1.9mm,width=1.45mm]},draw=diagblue!75,
    line width=.7pt},
  proofflow/.style={-{Stealth[length=1.9mm,width=1.45mm]},draw=diagsienna!80,
    dashed,line width=.7pt}
]
\node[state]      (input) at (27,0)     {$\widetilde\rho_{XYE}$};
\node[state]      (rot)   at (27,-14.5) {$\widetilde\rho^{\mathrm{rot}}_{XYZ\Mrec E}$};
\node[state]      (rec)   at (27,-29.5) {$\widetilde\rho^{\mathrm{rec}}_{XY\widehat Z Z\Mrec SVT_{\mathrm{ver}}E}$};
\node[state]      (acc)   at (27,-45.5) {$\widetilde\rho^{\mathrm{acc}}_{XY\widehat Z ZQ_0}$};
\node[proofstate] (ok)    at (27,-60)   {$\widetilde\rho^{\mathrm{ok}}_{XY\widehat Z ZQ_0}$};
\node[proofstate] (key)   at (27,-74.5) {$\widetilde\rho_{K_AK_BQ}^{\mathrm{ok}}$};

\draw[flow] (input) -- (rot);
\node[operation] at (57,-7.25) {
  Sample uniform $Z$ and form $\Mrec$ (quantised rotations and block norms).};

\draw[flow] (rot) -- (rec);
\node[operation] at (57,-22) {
  Append syndrome $S$, seed $V$ and tag $t_{\mathrm{ver}}$;
  decode $\widehat Z$ from $(X,\Mrec,S)$.};

\draw[flow] (rec) -- (acc);
\node[operation] at (57,-37.5) {
  Restrict to acceptance ($e_A\le A_+$, $e_B\le B_+$, decoding succeeds,
  $h_V^{\mathrm{ver}}(\widehat Z)=t_{\mathrm{ver}}$, $T_{\mathrm{up}}\le\tau$)
  and retain the public accept flag $C_{\mathrm{acc}}$.};

\draw[proofflow] (acc) -- (ok);
\node[operation] at (57,-52.75) {
  Restrict further to $\widehat Z=Z$ (proof-only selection;
  $\mathsf{ok}=\mathsf{acc}\cap\{\widehat Z=Z\}\subseteq\mathcal A$).};

\draw[flow] (ok) -- (key);
\node[operation] at (57,-67.25) {
  Announce independent seed $f$; set $K_A=h_f(\widehat Z)$,
  $K_B=h_f(Z)$, $Q=Q_0F$; discard $X,Y,\widehat Z,Z$.};
\end{tikzpicture}\par
\caption{\textbf{Auxiliary states and acceptance events.}
Bob sends $(\Mrec,S,V,t_{\mathrm{ver}})$ in one message, with $S=HZ$ and
$t_{\mathrm{ver}}=h_V^{\mathrm{ver}}(Z)$ stored in register $T_{\mathrm{ver}}$;
$Q_0=E\Mrec SVT_{\mathrm{ver}}C_{\mathrm{acc}}$ includes the public accept
flag $C_{\mathrm{acc}}$, and $Q=Q_0F$ adds the hashing seed. The first
two steps separate the analysis of $\Mrec$ from $(S,V,t_{\mathrm{ver}})$,
retaining $(X,Y)$ through decoding and testing. The dashed arrow and boxes mark
the proof-only selection of matching raw keys; no restriction is
renormalised.}
\label{fig:state-flow}
\end{figure}
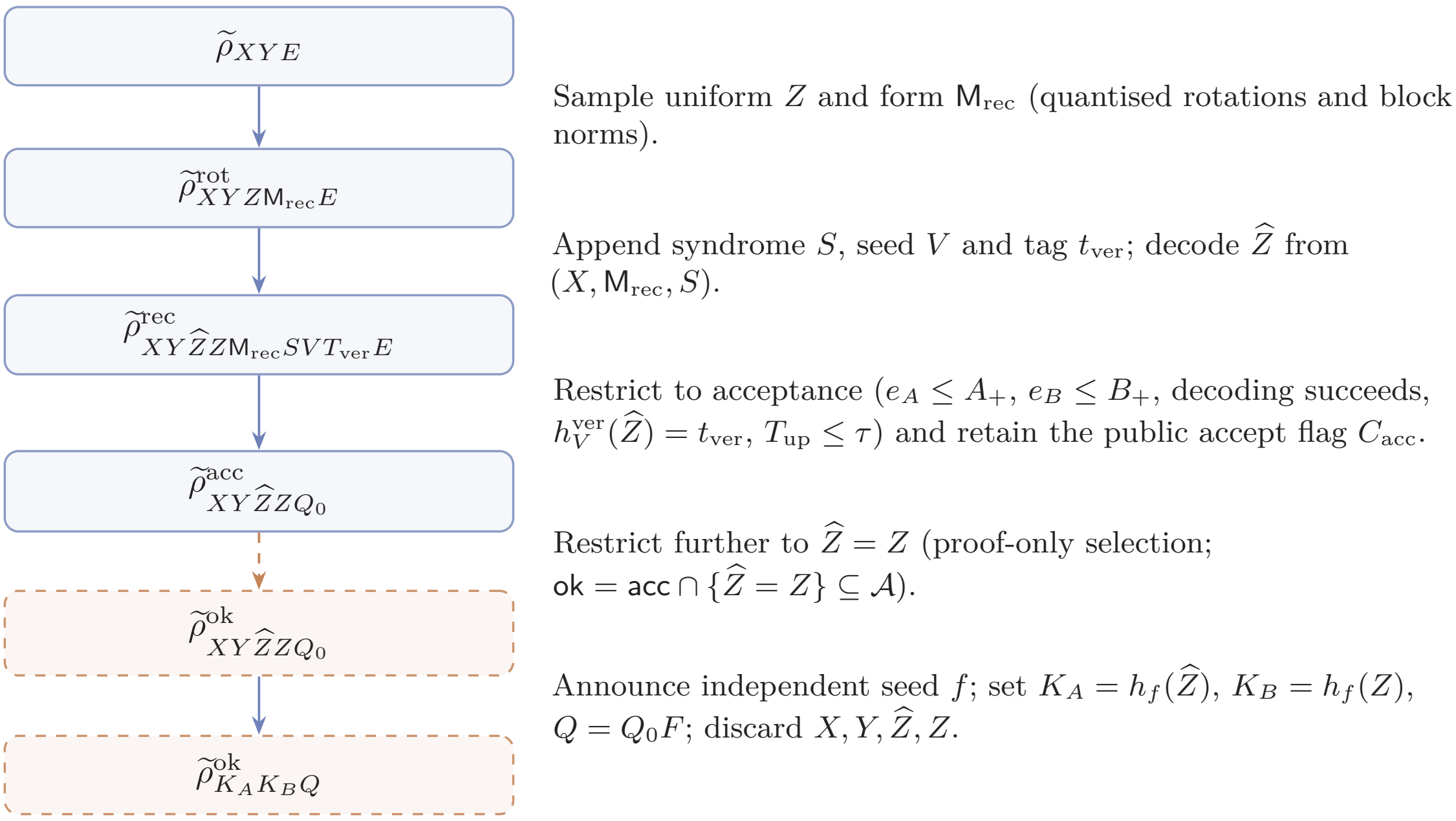

Bob sends $(\Mrec,S,V,h_V^{\mathrm{ver}}(Z))$ in a single
message.
We account for $\Mrec$ first and then for the syndrome and
verification tag.
Write $\widetilde\rho^{\mathrm{rot}}$ for the auxiliary state
after sampling $Z$ and forming the quantised rotations and block norms
in $\Mrec$.
For an isotropic Gaussian law on Bob's input $Y$, this map
produces a uniform $2n$-bit target $Z$ independent of $\Mrec$
(Lemma~\ref{lem:reference-law}).
For the reference mixture, $Z$ is therefore uniform and
independent of the joint system consisting of the announcement and Eve.
Applying this map to the operator inequality
\eqref{eq:main-reference-domination} therefore gives
\[
 H_{\min}(Z\mid\Mrec E)_{\widetilde\rho^{\mathrm{rot}}}\ge2n-b.
\]
This bound already accounts for all information revealed in
the multidimensional reconciliation message $\Mrec$.
Figure~\ref{fig:state-flow} follows the remaining processing through
$\widetilde\rho^{\mathrm{rec}}$, $\widetilde\rho^{\mathrm{acc}}$ and
$\widetilde\rho^{\mathrm{ok}}$; the next subsection accounts for its leakage.

\Needspace{10\baselineskip}
\subsection{Public communication and key extraction}
\label{v024:03-security-goal:s4}\label{rev:proof-hashing}
\label{sec:entropy-target}\label{sec:entropy-reconciliation}\label{sec:entropy-acceptance}
Write $Q_0$ for Eve and the public transcript before privacy
amplification, and $F$ for the register containing the fresh public hashing
seed $f$.
The final side information appearing in
\eqref{eq:security-criterion} is therefore $Q=Q_0F$.

Let $\rho_{ZQ_0}^{\mathrm{ok}}$ be the actual state on $\mathsf{ok}$
before privacy amplification. Applying the same classical processing to
$\widetilde\rho_{XYE}$ yields $\widetilde\rho_{ZQ_0}^{\mathrm{ok}}$
without increasing the trace distance. Because $\widetilde\rho_{XYE}$ has a nonnegative operator density
$\widetilde\rho_E(x,y)\ge0$, restricting to the classical event
$\mathsf{ok}$ before tracing out $(X,Y,\widehat Z)$ cannot increase the
$(Z,Q_0)$ marginal and therefore preserves the operator upper bound. By the standard
finite-message leakage chain rule~\cite[Eqs.~(19) and~(98)--(102)]{TL17},
revealing the $m$-bit syndrome and $r$-bit verification tag reduces the
min-entropy bound by at most $m+r$ bits, while the independent public
verification seed and acceptance restriction incur no additional cost.
Hence
\begin{subequations}\label{eq:entropy-target}
\begin{align}
 \bigl\|\rho_{ZQ_0}^{\mathrm{ok}}
       -\widetilde\rho_{ZQ_0}^{\mathrm{ok}}\bigr\|_1
      &\le\epsred,\label{eq:entropy-target-distance}\\
 H_{\min}(Z\mid Q_0)_{\widetilde\rho^{\mathrm{ok}}}
      &\ge h:=2n-n\bar\chi-\Deltafin-m-r.
      \label{eq:entropy-target-min}
\end{align}
\end{subequations}

\label{sec:entropy-hashing}
Quantum leftover hashing~\cite{LHL,BFS} now gives a secret key from the
auxiliary state. Choose a hashing error parameter $0<\epsPA<1$.
With an independent two-universal hash, the condition
\begin{align}\label{eq:security-hashing-length}
 \ell\le h-2\log_2(1/\epsPA)
\end{align}
ensures that the auxiliary joint-key output
$\widetilde\rho_{K_AK_BQ}^{\mathrm{ok}}$ obeys
\[
 \frac12\left\|\widetilde\rho_{K_AK_BQ}^{\mathrm{ok}}
  -\tau_{K_AK_B}^{\mathrm{ideal}}\otimes
       \widetilde\rho_Q^{\mathrm{ok}}\right\|_1
 \le\frac12\,2^{(\ell-h)/2}\le\frac{\epsPA}{2}.
\]
Replacing both the auxiliary state and its marginal by the actual ones
costs $\epsred$ in total ($\epsred/2$ for each term by trace-distance
contractivity and the triangle inequality). Adding the accepted runs
with unequal raw keys proves Theorem~\ref{thm:security} with
\begin{align}\label{eq:security-error-budget}
 \eps=\epsred+2^{-r}+\epsPA/2.
\end{align}
Since the actual and ideal abort branches coincide identically and the
accepted states remain unnormalised, the same bound holds for the
complete prepare-and-measure output via source
replacement~\cite{GCWTG03}. It remains to prove
Proposition~\ref{prop:main-continuous-record}.
\FloatBarrier

\section{Constructing the Gaussian reference for general attacks}
\label{sec:proof-strategy}

We now prove Proposition~\ref{prop:main-continuous-record}. Write
$\rho_{ABE}$ for the optical input and $\rho_{XYE}^{\mathcal A}$ for its
unnormalised heterodyne output restricted to $\mathcal A$. We pass
through a photon-truncated, rotationally invariant purification and its
$SU(2,2)$ Gaussian expansion (Section~\ref{v024:04-sketch:s1}), smooth
each Gaussian component with non-commuting spectral filters
(Section~\ref{sec:gaussian-smoothing}), and coherently recombine the
amplitudes before recovering Eve's system and the unrotated records
(Section~\ref{rev:return-records}). Neither the actual output nor its
approximation need be symmetric.

\subsection{An invariant purification and its Gaussian expansion}
\label{v024:04-sketch:s1}\label{rev:energy-cutoff}

Let $P_K$ project onto at most $K$ photons in Alice's and Bob's $2n$
modes, and let $I_E$ be the identity on Eve's system. Define
\[
 \rho_{ABE}^{\le K}=(P_K\otimes I_E)\rho_{ABE}(P_K\otimes I_E).
\]
Appendix~\ref{app:cutoff-proof} proves that replacing $\rho_{ABE}$ with
$\rho_{ABE}^{\le K}$ changes the subnormalised output on $\mathcal A$ by at most
$2\sqrt q$ in trace norm, where $q$ (Appendix~\ref{app:constants}) bounds
the probability of passing the energy test for inputs supported on more
than $K$ photons. We may therefore work with $\rho_{ABE}^{\le K}$ and
add $2\sqrt q$ to the final error.

\label{v024:04-sketch:s2}\label{rev:twirl-flag}
On the finite photon space, the exact rotational average of
Section~\ref{sec:optical-symmetry} can be realised with finitely many rotations $W_j=W_{U_j}$
with probabilities $p_j$. These passive optical transformations
mix Alice's modes by $U_j$ and Bob's by $\bar U_j$. A classical register $\mathfrak T$ retains the chosen
index $j$ in an orthonormal basis $\{|j\rangle\}$:
\[
 \widehat\rho_{ABE\mathfrak T}
 =\sum_jp_j(W_j\otimes I_E)\rho_{ABE}^{\le K}
       (W_j^\dagger\otimes I_E)\otimes|j\rangle\langle j|.
\]
Its Alice--Bob marginal
$\widehat\rho_{AB}=\Tr_{E\mathfrak T}
\widehat\rho_{ABE\mathfrak T}$ is invariant under every $W_U$.
Let $E_0$ be an auxiliary optical copy of $AB$. In the photon-number
basis $\{|k\rangle\}$ and its conjugate copy $\{|\bar l\rangle\}$,
one defines the canonical purification of $\widehat\rho_{AB}$ as
\[
 \begin{aligned}
 |\Psi\rangle_{ABE_0}
   &=\sum_{k,l}\langle k|\sqrt{\widehat\rho_{AB}}|l\rangle
         |k\rangle_{AB}\otimes|\bar l\rangle_{E_0},\\
 \Tr_{E_0}(|\Psi\rangle\langle\Psi|)&=\widehat\rho_{AB},
 \qquad \langle\Psi|\Psi\rangle=\Tr\widehat\rho_{AB}\le1.
 \end{aligned}
\]
The indices $k,l$ are occupation patterns of the $2n$ modes; only
patterns with at most $K$ photons contribute. The state $|\Psi\rangle_{ABE_0}$ is invariant under
$W_U\otimes\overline{W_U}$.

The purification and the flagged extension have the same $AB$ marginal.
As shown in Appendix~\ref{app:recovery}, projecting onto the
at-most-$K$-photon subspace of $E_0$ extends the purification recovery map to a
completely positive, trace-nonincreasing operation $\widehat{\mathcal R}$
from all of $E_0$ to $E\mathfrak T$ such that
\[
 (\operatorname{id}_{AB}\otimes\widehat{\mathcal R})(|\Psi\rangle\langle\Psi|)
   =\widehat\rho_{ABE\mathfrak T}.
\]
It recovers Eve's correlations and the rotation label from the auxiliary
system, allowing us to undo the rotation later.

\label{v024:04-sketch:s3}\label{rev:gaussian-components}
The Gaussian de Finetti construction now expands this invariant vector $ |\Psi\rangle_{ABE_0}$
in Gaussian products $|\Lambda\rangle^{\otimes n}$, where each normalised Gaussian state $|\Lambda\rangle$ has four modes:
one for Alice, one for Bob and two in $E_0$. Its label is a matrix
$\Lambda\in\mathbb C^{2\times2}$. For $0<\eta<1$, let $\nu_\eta$ be
the probability measure on $\Lambda\Lambda^\dagger\preceq\eta I_2$ from
Appendix~\ref{app:frame-proof}~\cite{GD}, where $I_2$ is the
$2\times2$ identity. For the admissible parameters of
Appendix~\ref{app:constants}, there are complex coefficients
$a_\Psi(\Lambda)$ such that (Lemma~\ref{lem:finite-frame})
\begin{align}\label{eq:sketch-frame}
 |\Psi\rangle
 =\int a_\Psi(\Lambda)|\Lambda\rangle^{\otimes n}\,d\nu_\eta(\Lambda),
 \qquad
 \int|a_\Psi(\Lambda)|^2\,d\nu_\eta(\Lambda)\le\cDF.
\end{align}
Here $\cDF$ is the Gaussian de Finetti coefficient specified in
Appendix~\ref{app:constants}. We next modify the measured Gaussian
components while preserving this quadratic control on the coefficients.

\subsection{Smoothing each Gaussian component}
\label{v024:04-sketch:s4}\label{sec:gaussian-smoothing}
Heterodyne measurement of Alice's and Bob's modes leaves, for
each outcome pair $x,y\in\mathbb C^n$, an unnormalised conditional
vector on $E_0$. We describe these vectors for each Gaussian component $\Lambda$
and for $|\Psi\rangle$, then approximate them to obtain the operator
bound on the $YE_0$ marginal.

For a fixed $\Lambda$, the conditional vectors before and after
restriction to $\mathcal A$ are
\[
 \begin{aligned}
 |v_\Lambda^0(x,y)\rangle
   &=\pi^{-n}(\langle x,\bar y|_{AB}\otimes I_{E_0})
           |\Lambda\rangle^{\otimes n},\\
 |v_\Lambda(x,y)\rangle
   &=\boldsymbol1_{\mathcal A}(x,y)|v_\Lambda^0(x,y)\rangle.
 \end{aligned}
\]
Here $|x,\bar y\rangle$ is the product coherent state used in the
heterodyne measurement; the conjugate follows our convention for Bob's
record.
For any vector $|v\rangle$, we write
\[
 [v]:=|v\rangle\langle v|,
 \qquad \Tr[v]=\langle v|v\rangle,
\]
without normalising $v$.
The squared norm of $|v_\Lambda^0(x,y)\rangle$ is the joint
outcome density, and $[v_\Lambda^0(x,y)]$ is the corresponding
unnormalised conditional state on $E_0$. The indicator
$\boldsymbol1_{\mathcal A}$ keeps precisely the outcomes passing the
idealised optical test $\mathcal A$.

By linearity, the $\mathcal A$-restricted conditional vector of the full purification is
\[
 |v_\Psi(x,y)\rangle
   =\int a_\Psi(\Lambda)|v_\Lambda(x,y)\rangle\,d\nu_\eta(\Lambda).
\]
We seek nearby vectors $|w_\Lambda(x,y)\rangle$ satisfying a component
operator bound. Section~\ref{rev:return-records} combines them into an approximation
$|w_\Psi(x,y)\rangle$ of $|v_\Psi(x,y)\rangle$ using the same
coefficients $a_\Psi$.

Let $g(\Lambda)$ be the Gaussian moment vector~\eqref{eq:statistics-auxiliary-moments}
of $|\Lambda\rangle$ (Appendix~\ref{app:optics}), and write $s_\Lambda=\E_{g(\Lambda)}|Y_i|^2$ for
Bob's complex variance before restriction to $\mathcal A$. His $n$-signal
density is $\gamma_{s_\Lambda}(y)$ from~\eqref{eq:v024-03-security-goal-04},
and we write $\gamma_{s,Y}$ for the corresponding classical probability law.
The normalised conditional and average states of $E_0$ are defined by
\[
 \gamma_{s_\Lambda}(y)\rho_{E_0\mid y}^{\Lambda}
   =\int[v_\Lambda^0(x,y)]\,dx,
 \qquad
 \rho_{E_0}^{\Lambda}
   =\int\gamma_{s_\Lambda}(y)\rho_{E_0\mid y}^{\Lambda}\,dy.
\]
Thus $\rho_{E_0\mid y}^{\Lambda}$ averages over Alice's outcome with
Bob's outcome fixed, while $\rho_{E_0}^{\Lambda}$ averages over both
records, always before restriction to $\mathcal A$.
To bound the $YE_0$ marginal, we seek amplitudes satisfying
\begin{align}\label{eq:sketch-component-targets}
 \begin{aligned}
 \int\bigl\||v_\Lambda(x,y)\rangle-|w_\Lambda(x,y)\rangle\bigr\|^2\,dx\,dy
   &\le\epsA,\\
 \int[w_\Lambda(x,y)]\,dx
   &\le2^{n\bar\chi+\Delta_{\mathrm{th}}}
          \gamma_{s_\Lambda}(y)\rho_{E_0}^{\Lambda},
 \end{aligned}
\end{align}
uniformly in $\Lambda$, with the second inequality holding for almost
every $y$. Here $u$ is the score test's confidence parameter, $t>0$
controls the filtering, and
\[
 \epsA=\max\{2e^{-t},e^{-u}\},
 \qquad
 \Delta_{\mathrm{th}}=\frac{(2+\sqrt2)\sqrt{nt}+t}{\ln2}.
\]
The first estimate limits the approximation error; the second supplies
the Gaussian product reference needed in Proposition~\ref{prop:main-continuous-record}.

There are two cases, according to whether $g(\Lambda)$ belongs to $\Gamma$.
For $g(\Lambda)\notin\Gamma$, define $|w_\Lambda(x,y)\rangle=0$.
The operator bound then holds trivially, and the score test gives
\[
 \int\bigl\||v_\Lambda(x,y)\rangle-|w_\Lambda(x,y)\rangle\bigr\|^2\,dx\,dy
   =\Prob_{g(\Lambda)}(\mathcal A)\le e^{-u}\le\epsA.
\] 
It remains to construct $|w_\Lambda\rangle$ for $g(\Lambda)\in\Gamma$.
Gaussian conditioning gives $\rho_{E_0\mid y}^{\Lambda}$ a covariance
independent of $y$; only its displacement depends on $y$.
Displacements are unitary, so these conditional states have the same
density-operator eigenvalues. Writing $S$ for von Neumann entropy in bits,
the Gaussian product structure and the definition of $\Gamma$ give
\[
 S(\rho_{E_0}^{\Lambda})-S(\rho_{E_0\mid y}^{\Lambda})
   =n\chi(g(\Lambda))\le n\bar\chi.
\]
Before restriction to the optical test event $\mathcal A$, the $YE_0$ density at $y$ is
$\gamma_{s_\Lambda}(y)\rho_{E_0\mid y}^{\Lambda}$. The operator bound we want to prove therefore compares this conditional state with the average state
$\rho_{E_0}^{\Lambda}$. Such a comparison is stronger than the entropy
bound: for a unit eigenvector $|e_i\rangle$ of $\rho_{E_0}^{\Lambda}$
with eigenvalue $\lambda_i>0$, any factor $C$ satisfying
$\rho_{E_0\mid y}^{\Lambda}\le C\rho_{E_0}^{\Lambda}$ must obey
\[
 C\ge\frac{\langle e_i|\rho_{E_0\mid y}^{\Lambda}|e_i\rangle}{\lambda_i}.
\]
The entropy difference alone does not control these ratios; a small
average-state eigenvalue can require a large comparison factor.

To bridge this gap between the von Neumann entropy difference and an
operator inequality, the filters play the role of an explicit,
amplitude-level asymptotic equipartition property: they smooth away the
atypical spectral tails of the $n$-copy product states so that the
smoothed conditional state obeys an operator bound governed by
$n\chi(g(\Lambda))+\Delta_{\mathrm{th}}$. Specifically, we construct
$|w_\Lambda\rangle$ by first capping large conditional eigenvalues, then
attenuating contributions along eigenvectors with small average-state
eigenvalues. Let $\lambda_i$ and $\mu_j$ denote the
positive eigenvalues of $\rho_{E_0}^{\Lambda}$ and
$\rho_{E_0\mid y}^{\Lambda}$, respectively. Their spectral weights give
\[
 \sum_i\lambda_i(-\log_2\lambda_i)=S(\rho_{E_0}^{\Lambda}),
 \qquad
 \sum_j\mu_j(-\log_2\mu_j)=S(\rho_{E_0\mid y}^{\Lambda}).
\]
The negative logarithms concentrate around these means. Applying
Lemma~\ref{lem:thermal-concentration} to the $2n$ unconditional and
$n$ conditional thermal factors gives the thresholds
\[
 \alpha=2^{-S(\rho_{E_0}^{\Lambda})}e^{-2\sqrt{nt}-t},
 \qquad
 \beta=2^{-S(\rho_{E_0\mid y}^{\Lambda})}e^{\sqrt{2nt}},
\]
for which the two spectral tails have small total weight:
\[
 \sum_{i:\,\lambda_i<\alpha}\lambda_i\le e^{-t},
 \qquad
 \sum_{j:\,\mu_j>\beta}\mu_j\le e^{-t}.
\]
Define the state-dependent filters
\[
 \begin{aligned}
 F_\Lambda&=f_\alpha(\rho_{E_0}^{\Lambda}),
 &f_\alpha(s)&=\sqrt{\min\{1,s/\alpha\}},\\
 G_{\Lambda,y}&=g_\beta(\rho_{E_0\mid y}^{\Lambda}),
 &g_\beta(s)&=\sqrt{\beta/\max\{\beta,s\}},\qquad s\ge0.
 \end{aligned}
\]
Each scalar function acts in the eigenbasis of its density operator:
$F_\Lambda$ multiplies an eigenvector of $\rho_{E_0}^{\Lambda}$ with
eigenvalue $s$ by $f_\alpha(s)$, and $G_{\Lambda,y}$ acts analogously
on the eigenvectors of $\rho_{E_0\mid y}^{\Lambda}$. Both filters are
positive contractions. The scalar inequalities
$f_\alpha(s)^2\le s/\alpha$ and
$s\,g_\beta(s)^2=\min\{s,\beta\}\le\beta$ give
\[
 F_\Lambda^2\le\rho_{E_0}^{\Lambda}/\alpha,
 \qquad
 G_{\Lambda,y}\rho_{E_0\mid y}^{\Lambda}G_{\Lambda,y}
   \le\beta I_{E_0}.
\]
We finally define
\[
 |w_\Lambda(x,y)\rangle
   =F_\Lambda G_{\Lambda,y}|v_\Lambda(x,y)\rangle
 \qquad\bigl(g(\Lambda)\in\Gamma\bigr).
\]
Dropping the indicator $\boldsymbol1_{\mathcal A}$ when integrating
the positive density gives
\[
 \begin{aligned}
 \int[w_\Lambda(x,y)]\,dx
 &\le\gamma_{s_\Lambda}(y)
       F_\Lambda G_{\Lambda,y}\rho_{E_0\mid y}^{\Lambda}
       G_{\Lambda,y}F_\Lambda\\
 &\le\beta\gamma_{s_\Lambda}(y)F_\Lambda^2\\
 &\le(\beta/\alpha)\gamma_{s_\Lambda}(y)\rho_{E_0}^{\Lambda}.
 \end{aligned}
\]
The thresholds give precisely the desired exponent:
\[
 \log_2(\beta/\alpha)
   =n\chi(g(\Lambda))+\Delta_{\mathrm{th}}
   \le n\bar\chi+\Delta_{\mathrm{th}}.
\]
The spectral tail bounds also control the weight affected by each filter:
\[
 \Tr[(I-F_\Lambda^2)\rho_{E_0}^{\Lambda}]\le e^{-t},
 \qquad
 \Tr[(I-G_{\Lambda,y}^2)\rho_{E_0\mid y}^{\Lambda}]
   \le e^{-t}.
\]
Although $F_\Lambda$ and $G_{\Lambda,y}$ do not commute,
Lemma~\ref{lem:averaged-disturbance} and
Corollary~\ref{lem:gaussian-component} in Appendix~\ref{app:concentration}
show that the integrated squared-amplitude disturbance is at most
$2e^{-t}\le\epsA$. Thus the amplitudes $|w_\Lambda\rangle$ satisfy both
estimates in~\eqref{eq:sketch-component-targets}.

\subsection{Combining the components and recovering the records}
\label{v024:04-sketch:s5}\label{rev:return-records}
We now use the two component estimates to construct one approximation
for the full purification, then transfer it to the original data.
The $\mathcal A$-restricted heterodyne output of $|\Psi\rangle$ is
\[
 \Psi_{XYE_0}^{\mathcal A}
   =\int[x,y]_{XY}\otimes[v_\Psi(x,y)]\,dx\,dy.
\]
Here $[x,y]_{XY}$ labels the classical records, and the integral
represents the classical--quantum state with operator density
$[v_\Psi(x,y)]$ on $E_0$. 

First combine the modified vectors with the coefficients $a_\Psi$:
\[
 |\widehat w_\Psi(x,y)\rangle
   =\int a_\Psi(\Lambda)|w_\Lambda(x,y)\rangle\,d\nu_\eta(\Lambda).
\]
The coherent sum is taken before the outer product, retaining the cross
terms between Gaussian components.
Apply Cauchy--Schwarz to the integral over $\Lambda$ for each $(x,y)$,
then integrate over the records. The coefficient bound and the uniform
component error give
\[
 \begin{aligned}
 &\int\bigl\||v_\Psi(x,y)\rangle-|\widehat w_\Psi(x,y)\rangle\bigr\|^2\,dx\,dy\\
 &\quad\le\left(\int|a_\Psi(\Lambda)|^2\,d\nu_\eta(\Lambda)\right)
   \int\!\left(\int\bigl\||v_\Lambda(x,y)\rangle-|w_\Lambda(x,y)\rangle\bigr\|^2\,dx\,dy\right)d\nu_\eta(\Lambda)\\
 &\quad\le\cDF\epsA,
 \end{aligned}
\]
since $\nu_\eta$ is a probability measure.

To obtain a subnormalised state, set
\[
 \begin{aligned}
 s_\Psi&=\max\!\left\{1,
   \left(\int\|\,|\widehat w_\Psi(x,y)\rangle\|^2\,dx\,dy\right)^{1/2}\right\},\\
 |w_\Psi(x,y)\rangle&=|\widehat w_\Psi(x,y)\rangle/s_\Psi.
 \end{aligned}
\]
Then $\int\|\,|w_\Psi(x,y)\rangle\|^2\,dx\,dy\le1$.
Since $\int\|\,|v_\Psi(x,y)\rangle\|^2\,dx\,dy\le1$, scaling down onto
the unit $L^2$ ball cannot increase the distance to $|v_\Psi\rangle$
(as follows from Cauchy--Schwarz):
\[
 \begin{aligned}
 \int\bigl\||v_\Psi(x,y)\rangle-|w_\Psi(x,y)\rangle\bigr\|^2\,dx\,dy
 &\le\int\bigl\||v_\Psi(x,y)\rangle-|\widehat w_\Psi(x,y)\rangle\bigr\|^2\,dx\,dy\\
 &\le\cDF\epsA.
 \end{aligned}
\]
Applying Cauchy--Schwarz to the inner product with an arbitrary vector
also gives
\[
 [w_\Psi(x,y)]\le[\widehat w_\Psi(x,y)]
   \le\cDF\int[w_\Lambda(x,y)]\,d\nu_\eta(\Lambda).
\]
Define
\[
 \widetilde\Psi_{XYE_0}^{\mathcal A}
   =\int[x,y]_{XY}\otimes[w_\Psi(x,y)]\,dx\,dy.
\]
For any vectors $|v\rangle,|w\rangle$, the outer-product inequality is
\[
 \|[v]-[w]\|_1
 \le\bigl(\|\,|v\rangle\|+\|\,|w\rangle\|\bigr)
       \bigl\||v\rangle-|w\rangle\bigr\|.
\]
Applying this at each $(x,y)$, integrating and using Cauchy--Schwarz
gives the trace-distance bound below. Integrating the bound on
$[w_\Psi(x,y)]$ over $x$ and using~\eqref{eq:sketch-component-targets}
gives the operator bound.
The two conclusions are
\[
 \begin{aligned}
 \bigl\|\Psi_{XYE_0}^{\mathcal A}
      -\widetilde\Psi_{XYE_0}^{\mathcal A}\bigr\|_1
    &\le2\sqrt{\cDF\epsA},\\
 \widetilde\Psi_{YE_0}^{\mathcal A}
    &\le\cDF\,2^{n\bar\chi+\Delta_{\mathrm{th}}}
       \int\gamma_{s_\Lambda,Y}\otimes\rho_{E_0}^{\Lambda}
               \,d\nu_\eta(\Lambda).
 \end{aligned}
\]

We have obtained both bounds for the measured purification on $XYE_0$.
We now transfer them to the original, possibly non-symmetric data and
Eve's system $E$. Write $\rho_{XYE}^{\le K,\mathcal A}$ for the
$\mathcal A$-restricted heterodyne output of the truncated original input $\rho_{ABE}^{\le K}$,
without renormalising. It retains the original correlations with $E$;
$\Psi_{XYE_0}^{\mathcal A}$ comes from the invariant purification on
$ABE_0$.

Let $\mathcal R_{\mathrm{rec}}$ denote the operation that applies
$\widehat{\mathcal R}$ to $E_0$, undoes the recorded rotation on $X,Y$,
and discards $\mathfrak T$. Rotation invariance of $\mathcal A$ gives
\[
 \mathcal R_{\mathrm{rec}}(\Psi_{XYE_0}^{\mathcal A})
    =\rho_{XYE}^{\le K,\mathcal A},
 \qquad
 \widetilde\rho_{XYE}
    :=\mathcal R_{\mathrm{rec}}(\widetilde\Psi_{XYE_0}^{\mathcal A}).
\]
This completely positive, trace-nonincreasing operation contracts the
trace distance. It also preserves the operator bound: isotropy gives
$\gamma_s(Uy)=\gamma_s(y)$, so the recovered reference is
\[
 R_{YE}=\int\gamma_{s_\Lambda,Y}\otimes
   \Tr_{\mathfrak T}
       \widehat{\mathcal R}(\rho_{E_0}^{\Lambda})\,d\nu_\eta(\Lambda).
\]
Appendix~\ref{app:recovery} gives the recovery construction and
coordinate-inversion check.
Adding the cutoff error proves Proposition~\ref{prop:main-continuous-record}, with
\[
 \Deltafin=\Delta_{\mathrm{th}}+\log_2\cDF,
 \qquad
 \epsred=2\sqrt q+2\sqrt{\cDF\epsA}.
\]

\section{Discussion}\label{sec:discussion}\label{sec:conclusion}

We have combined the Gaussian de Finetti reduction with a finite-key
entropy bound and finite multidimensional reconciliation to analyse
Gaussian-modulated heterodyne CVQKD against general attacks. The optical
symmetry is used before classical postprocessing, so the protocol needs
neither an active rotation of the data nor a covariant decoder. The
analysis retains both measurement records while constructing a nearby
state with bounded information, and then applies the actual decoding,
verification and acceptance rules. A single quadratic score controls the
Gaussian Holevo information through a global affine bound. This gives
explicit key-length and security-error formulas that include finite
announcement precision, public leakage and the cost of the reduction.

Our security theorem relies on an idealised optical model: exact
Gaussian-modulated coherent-state preparation with known modulation
variance, ideal heterodyne detection with unit efficiency, zero electronic
noise, infinite resolution and unlimited bandwidth, fresh trusted local
randomness, and an authenticated classical channel. (By contrast,
Theorem~\ref{thm:security} makes no assumption on the reconciliation
decoder beyond measurability and taking only $(X,\Mrec,S)$ as inputs;
only the numerical illustrations assume a net reconciliation efficiency.)
Relaxing these assumptions varies in difficulty according to whether the
passive $U(n)$ symmetry is preserved. Mode-independent linear detector
imperfections, such as fixed detection efficiency and independent
isotropic Gaussian electronic noise of equal variance, commute with
passive linear optics, so extending the Gaussian de
Finetti reduction is in principle straightforward once the Holevo bound
and energy test are adapted. Finite analogue-to-digital resolution or range clipping at the receiver
can likewise be analysed after the optical symmetry step, though doing so
is not automatic: quantising $Y$ before reconciliation requires re-proving
target--announcement independence (or bounding the resulting leakage, for
instance on zero-radius blocks) and accounting for the underlying optical
energy on range overflow. By contrast, preparation imperfections
that break exact $U(n)$ invariance across the $n$ optical modes, such as
modulator nonlinearities, finite-bandwidth inter-symbol correlations or
discrete constellations, require replacing or quantitatively approximating
the symmetry step itself.

A natural open question is whether discrete-modulation protocols can be
analysed by a similar route. The asymptotic bounds of Denys, Brown and
Leverrier~\cite{DBL21} use Gaussian extremality to bound Eve's information
for arbitrary modulation and approach the Gaussian-modulation rates as
the constellation approximates a Gaussian distribution. Turning this
connection into a finite-key argument of the form developed here would
require a replacement for the exact passive-rotation symmetry of the
Gaussian source, with quantitative control of the resulting entropy cost.
The asymptotic comparison alone does not provide that reduction.

For discrete-modulated CVQKD, composable finite-size security against
coherent attacks has been established for binary modulation with digital
signal processing~\cite{MMSK21} and for four-state protocols via entropy
accumulation, initially using photon-number cutoffs in the rate
evaluation~\cite{BPWFA24,PBALA25} and more recently combined with
rigorous dimension reduction~\cite{NAAP26,KGBK26}.
In particular, the recent preprint by Kamin, George, Burniston and
Kanitschar~\cite{KGBK26}---using an infinite-dimensional
marginal-constrained entropy accumulation theorem---illustrates a
four-state protocol whose finite-key rates are substantially smaller than
the Gaussian example here: at $10$ km and $n=10^8$, their Fig.~3 gives a
few $10^{-2}$ bits per channel use, compared with $0.222$ in
Table~\ref{tab:loss-budget}.
This compares the reported examples, whose modulation, testing overhead,
reconciliation assumptions and security parameters differ; their security
parameter is $10^{-80}$, whereas Table~\ref{tab:loss-budget} uses
$10^{-10}$. Tightening our Table~\ref{tab:loss-budget} design to security
parameter $10^{-80}$ (by tightening $t$, $u$, $r$ and $\epsPA$ while keeping the
optical and reconciliation parameters fixed) reduces the rate only
modestly, from $0.222$ to $0.201$ bits per signal. It leaves open whether
a Gaussian-optimality-based approach can give tighter finite-key bounds
for larger discrete constellations.

Further work can optimise the score, protocol parameters and
reconciliation codes, and extend the formalised analysis to the
trusted-detector and finite-resolution models discussed above. Designing
finite-message reconciliation codes that achieve the net efficiency
assumed in the numerical examples is a separate task. The finite-key security and correctness bounds of
Theorem~\ref{thm:security} are checked in Lean, including conservative
coefficient rounding of the score; this complements the recent
machine-checked verification of finite-key BB84 in Rocq~\cite{DJZZ26},
extending end-to-end formal verification to continuous-variable protocols
on infinite-dimensional Hilbert spaces. The exact scope of the
formalisation and the auxiliary asymptotic statements left outside it are
detailed in Appendix~\ref{app:formalisation}.

\paragraph{AI disclosure.}
This work began with the author asking OpenAI's GPT-6 Astra to audit the
security proofs of Refs.~\cite{L15,GD}---checking whether any technical
gaps were fixable---and combine their arguments into a complete finite-key
proof, and then asking whether it could formalise the intuition that
active symmetrisation is unnecessary. GPT-6 Astra developed the resulting
proof strategy---including the pre-postprocessing operator
inequality---and carried out the complete Lean~4 formalisation. Both
OpenAI's GPT-6 Astra and Google's Gemini~4 Neon were used for drafting,
reviewing and editing the manuscript. The author directed the project,
reviewed and takes responsibility for the final paper, while the main
finite-key security theorem is independently verified by the Lean kernel
as documented in Appendix~\ref{app:formalisation}.

\label{main-body-end}
\clearpage
\phantomsection
\label{references-start}
\pdfbookmark[1]{References}{bibliography}

\label{main-text-end}
\clearpage
\appendix
\section*{Overview of the appendices}
\addcontentsline{toc}{section}{Overview of the appendices}

The appendices supply the technical derivations and formalisation details
omitted from the main text.
Appendix~\ref{app:holevo-score} proves the global affine Holevo bound
(Proposition~\ref{prop:main-affine-holevo}) and explains its conservative
finite-precision rounding.
Appendix~\ref{app:reconciliation} specifies the quantised
eight-dimensional reconciliation message $\Mrec$ and bounds the
score-reconstruction error.
Appendix~\ref{app:energy} collects the explicit reduction constants and
proves the photon-cutoff, virtual-recovery, truncated $SU(2,2)$ frame and
asymptotic-scaling bounds.
Appendix~\ref{app:concentration} establishes the score and thermal
concentration inequalities together with the non-commuting filter
disturbance bound.
Appendix~\ref{app:numerical-methods} records the channel model,
reconciliation prescription and parameters for the numerical
illustrations, and Appendix~\ref{app:formalisation} summarises the Lean~4
formalisation.

\section{Global affine bound on the Holevo information}
\label{app:holevo-score}

The goal of this appendix is to prove
Proposition~\ref{prop:main-affine-holevo}: for any interior point
$g_*\in\mathcal G$, the tangent hyperplane to the Holevo function
$\chi(g)$ at $g_*$ is a global upper bound on $\chi$ over the entire
physical domain $\mathcal G$, and its gradient defines a nonnegative
quadratic score of the form~\eqref{eq:score}. Concretely, we need two
properties: (i)~$\chi$ is concave on $\mathcal G$, and (ii)~the $2\times2$
Hermitian matrix $M_{\mathrm H,*}$ representing $\nabla\chi(g_*)$ is
positive semidefinite with strictly positive Bob entry
$(M_{\mathrm H,*})_{22}>0$. Section~\ref{app:optics} collects the Gaussian
covariance, physical domain and Holevo formula needed as inputs;
Section~\ref{app:holevo-proof} proves both properties simultaneously via a
short integral representation; and Section~\ref{app:score-coefficients}
notes how finite-precision rounding preserves the global bound.

\subsection{Covariance, physical domain and Holevo formula}
\label{app:confidence}\label{app:holevo}\label{app:optics}

In the quadrature ordering $(q_A,p_A,q_B,p_B)$ normalised to vacuum
variance one, a centred, jointly circular two-mode Gaussian state $\rho_{AB}(g)$ with
heterodyne moments $g=(s_A,s_B,\Rea\zeta,\Ima\zeta)$ and moment matrix
$\Sigma(g)=\bigl(\begin{smallmatrix}s_A&\zeta\\\bar\zeta&s_B\end{smallmatrix}\bigr)$
has $4\times4$ quadrature covariance
\begin{align}\label{eq:gaussian-physical-covariance}
 V_{AB}&=\begin{pmatrix}(2s_A-1)I_2&Z_\zeta\\Z_\zeta^T&(2s_B-1)I_2\end{pmatrix},
 &Z_\zeta&=2\begin{pmatrix}\Rea\zeta&-\Ima\zeta\\-\Ima\zeta&-\Rea\zeta\end{pmatrix}.
\end{align}
In particular, each $SU(2,2)$ Gaussian vector $|\Lambda\rangle$ with
$\Lambda\in\D=\{\Lambda\in\C^{2\times2}:I_2-\Lambda\Lambda^\dagger\succ0\}$
appearing in the de Finetti expansion of Appendix~\ref{app:finite-frame}
has an Alice--Bob covariance of the
form~\eqref{eq:gaussian-physical-covariance}, with moments
$s_A=[(I_2-\Lambda\Lambda^\dagger)^{-1}]_{11}$,
$s_B=s_\Lambda=[(I_2-\Lambda^\dagger\Lambda)^{-1}]_{11}$ and
$\zeta=\overline{[(I_2-\Lambda\Lambda^\dagger)^{-1}\Lambda]_{11}}$~\cite[Theorem~26]{SU}.
Applying the uncertainty condition~\cite[Eqs.~(17) and~(45)]{Weedbrook12}
to~\eqref{eq:gaussian-physical-covariance} shows that $g$ lies in the
physical domain $\mathcal G$ if and only if
\begin{align}\label{eq:score-physical-domain}
 s_A,s_B\ge1,\quad s_As_B-|\zeta|^2\ge\max(s_A,s_B)
 \quad\Longleftrightarrow\quad
 \Sigma(g)\succeq\diag(1,0),\ \Sigma(g)\succeq\diag(0,1).
\end{align}
Hence $\mathcal G$ is closed and convex, and adding $\eps I_2$
($\eps>0$) to any physical moment matrix yields an interior point
where both matrix inequalities are strict.

Standard Gaussian-state calculus~\cite[Eqs.~(44)--(49) and~(65)]{Weedbrook12}
gives the heterodyne outcome law and spectra of the purification
$|\Lambda\rangle^{\otimes n}$ on $\mathcal H_n\otimes E_0$. Bob's marginal is
$\gamma_{s_\Lambda}(y)$, and Alice's single-signal conditional covariance
after Bob's outcome $y\in\C$ is $V_{A|y}=(2v_c-1)I_2$ with
$v_c=s_A-|\zeta|^2/s_B\ge1$; only the displacement depends on $y$.
By Williamson normal form and the Schmidt decomposition of pure states,
the unconditional marginal $\rho_{E_0}^\Lambda$ has the same positive
spectrum (with multiplicities) as $2n$ thermal modes ($n$ each with mean
photon numbers $(\nu_\pm-1)/2$), while the conditional state
$\rho_{E_0\mid y}^\Lambda$ has the same positive spectrum as $n$ thermal
modes with mean photon number $(\nu_c-1)/2$, independent of $y$, where
\begin{align}\label{eq:symplectic}
 \nu_\pm&=\sqrt{(s_A+s_B-1)^2-4|\zeta|^2}\pm|s_A-s_B|,
 &\nu_c&=2s_A-1-\frac{2|\zeta|^2}{s_B}.
\end{align}
With the thermal entropy $h(x)=(x+1)\log_2(x+1)-x\log_2 x$,
Eve's Holevo information per signal in bits is therefore
\begin{align}\label{eq:holevo}
 \chi(g)&=h\!\left(\frac{\nu_+-1}{2}\right)
         +h\!\left(\frac{\nu_--1}{2}\right)
         -h\!\left(\frac{\nu_c-1}{2}\right).
\end{align}

\paragraph{Matrix form of the score.}
To connect gradients of $\chi$ with the residual score~\eqref{eq:score},
define the uncentred empirical moment matrix $\widehat\Sigma$ and the
normalised score matrix $M\succeq0$ by
\begin{align}\label{eq:score-matrix}
 \widehat\Sigma&=\begin{pmatrix}e_A&e_{\mathrm{re}}+ie_{\mathrm{im}}\\
 e_{\mathrm{re}}-ie_{\mathrm{im}}&e_B\end{pmatrix},
 &M&=\begin{pmatrix}\delta+|a|^2&-a\\-\bar a&1\end{pmatrix}.
\end{align}
Direct expansion gives $T(X,Y)=\Tr(M\widehat\Sigma)$ and
$\mu_g=\E_g T=\Tr(M\Sigma(g))$. Conversely, any $2\times2$ Hermitian
matrix $M_{\mathrm H}\succeq0$ with $\kappa_{\mathrm H}:=(M_{\mathrm H})_{22}>0$
normalises to $M=M_{\mathrm H}/\kappa_{\mathrm H}$ with
\begin{align}\label{eq:matrix-residual-inverse}
 a&=-\frac{(M_{\mathrm H})_{12}}{\kappa_{\mathrm H}},
 &\delta&=\frac{(M_{\mathrm H})_{11}}{\kappa_{\mathrm H}}-|a|^2\ge0,
\end{align}
so that $\Tr(M_{\mathrm H}\Sigma(g))=\kappa_{\mathrm H}\mu_g$.

\subsection{Integral representation and proof of Proposition~\ref{prop:main-affine-holevo}}
\label{app:holevo-proof}

Because~\eqref{eq:holevo} expresses $\chi(g)$ as a difference of concave
functions of the nonlinear eigenvalues~\eqref{eq:symplectic}, checking
concavity and $M_{\mathrm H,*}\succeq0$ by direct differentiation is
awkward. We instead rewrite the thermal entropy as an elementary integral
that combines all three terms into a single concave integrand; both
concavity and positive semidefiniteness of the tangent matrix then follow
directly.

Write $x=s_A$, $y=s_B$, $z=\zeta$ and $Q=xy-|z|^2=\det\Sigma$ locally in
this subsection, and set $D=\sqrt{(x+y-1)^2-4|z|^2}$. The three mean
photon numbers appearing in~\eqref{eq:holevo} are
\begin{align}\label{eq:thermal-occupations}
 N_1&=\frac{D+x-y-1}{2},
 &N_2&=\frac{D-x+y-1}{2},
 &N_c&=\frac{Q}{y}-1,
\end{align}
so $\{N_1,N_2\}=\{(\nu_+-1)/2,(\nu_--1)/2\}$ and $N_c=(\nu_c-1)/2$.
All three are nonnegative on $\mathcal G$ and strictly positive in its
interior. Working temporarily in nats (to avoid carrying factors of
$\ln 2$ while differentiating) with $H(N)=(N+1)\ln(N+1)-N\ln N$, we have
$\chi_{\mathrm{nat}}(\Sigma)=(\ln 2)\chi(g)=H(N_1)+H(N_2)-H(N_c)$.
Using the elementary identity $\int_0^1\ln(N+\theta)\,d\theta=H(N)-1$
(valid for all $N\ge0$, and equivalently $\int_0^1\ln(N+1-\theta)\,d\theta=H(N)-1$),
we pair the three logarithms inside a single integral. For $0<\theta<1$,
define
\begin{align}\label{eq:holevo-AB-theta}
 A_\theta&=(x-\theta)(y-1+\theta)-|z|^2=(N_1+1-\theta)(N_2+\theta),\\
 B_\theta&=(x-\theta)y-|z|^2=y(N_c+1-\theta),\nonumber
\end{align}
where the factorisations follow by expanding both sides. Integrating
$\ln A_\theta-\ln B_\theta$ over $\theta\in(0,1)$ yields
\begin{align}\label{eq:holevo-integral}
 \chi_{\mathrm{nat}}(\Sigma)
 &=1+\ln y+\int_0^1\bigl(\ln A_\theta-\ln B_\theta\bigr)\,d\theta.
\end{align}

At an interior reference $g_*=(x_*,y_*,\Rea z_*,\Ima z_*)\in\mathcal G$,
define the tangent constant $c_*=\chi(g_*)-\nabla\chi(g_*)\cdot g_*$ and
the $2\times2$ Hermitian gradient matrix $M_{\mathrm H,*}$ in bits by
\begin{align}\label{eq:tangent-matrix}
 M_{\mathrm H,*}&=\left.\begin{pmatrix}
  \partial_{s_A}\chi & (\partial_{\Rea\zeta}\chi+i\partial_{\Ima\zeta}\chi)/2\\
  (\partial_{\Rea\zeta}\chi-i\partial_{\Ima\zeta}\chi)/2 & \partial_{s_B}\chi
 \end{pmatrix}\right|_{g_*},
\end{align}
so the affine tangent at $g_*$ is $c_*+\Tr(M_{\mathrm H,*}\Sigma(g))$.

\begin{proof}[Proof of Proposition~\ref{prop:main-affine-holevo}]
Fix $0<\theta<1$ and set $w=x-\theta$, $\beta=1-\theta$ and
$t=y-|z|^2/w$. Physicality~\eqref{eq:score-physical-domain} gives
$w>0$ and $t>\beta$. Since $|z|^2/w$ is jointly convex in $(w,z)$ for
$w>0$, $t$ is concave in the moments. The scalar function
$\phi_\beta(t)=\ln(t-\beta)-\ln t$ is increasing and concave on
$(\beta,\infty)$, so $\ln A_\theta-\ln B_\theta=\phi_\beta(t)$ is
concave on $\mathcal G$. Adding $\ln y$ and integrating
in~\eqref{eq:holevo-integral} shows that $\chi$ is concave on $\mathcal G$.

At an interior point $g_*$, strict physicality gives uniform positive
lower bounds on $A_\theta$ and $B_\theta$ for $\theta\in[0,1]$ in a
neighbourhood of $g_*$, permitting differentiation under the integral.
Concavity yields $\chi(g)\le c_*+\Tr(M_{\mathrm H,*}\Sigma(g))$ on the
interior, and continuity of~\eqref{eq:holevo} extends it to the boundary
of $\mathcal G$.

With $w_*=x_*-\theta$, $t_*=y_*-|z_*|^2/w_*$ and
$a_\theta=\beta/[t_*(t_*-\beta)]>0$, differentiating~\eqref{eq:holevo-integral}
gives $M_{\mathrm H,*}^{\mathrm{nat}}=(\ln 2)M_{\mathrm H,*}$ as a
positive mixture of rank-one matrices:
\begin{align}\label{eq:score-integral-matrix}
 M_{\mathrm H,*}^{\mathrm{nat}}
 =\diag(0,1/y_*)+\int_0^1 a_\theta
  \begin{pmatrix}|z_*|^2/w_*^2 & -z_*/w_*\\ -\bar z_*/w_* & 1\end{pmatrix}d\theta.
\end{align}
The integrand is $a_\theta v_\theta v_\theta^\dagger$ for
$v_\theta=(-z_*/w_*,1)^T$, so $M_{\mathrm H,*}\succeq0$ and
$(M_{\mathrm H,*})_{22}\ge 1/(y_*\ln 2)>0$. Applying~\eqref{eq:matrix-residual-inverse}
to $M_{\mathrm H}=M_{\mathrm H,*}$ and $c=c_*$ yields
$\chi(g)\le c+\kappa_{\mathrm H}\mu_g$ with $\kappa_{\mathrm H}>0$ and
$\delta\ge0$.
\end{proof}

\subsection{Conservative finite-precision rounding}
\label{app:score-coefficients}

For numerical implementation and formal verification, the exact tangent
parameters $(c_*,M_{\mathrm H,*})$ at an interior reference $g_*$ (computed
directly by differentiating~\eqref{eq:holevo} in~\eqref{eq:tangent-matrix})
can be rounded conservatively onto a finite grid without losing the global
bound. Because every physical moment matrix satisfies $\Sigma(g)\succeq0$
on $\mathcal G$, any rounded parameters $(c,M_{\mathrm H})$ obeying
$c\ge c_*$ and $M_{\mathrm H}\succeq M_{\mathrm H,*}$ satisfy
$\Tr(M_{\mathrm H}\Sigma(g))\ge\Tr(M_{\mathrm H,*}\Sigma(g))$ and hence
preserve $\chi(g)\le c+\Tr(M_{\mathrm H}\Sigma(g))$ on all of $\mathcal G$.
In particular, $\kappa_{\mathrm H}:=(M_{\mathrm H})_{22}\ge(M_{\mathrm H,*})_{22}>0$,
and normalising $M=M_{\mathrm H}/\kappa_{\mathrm H}$
via~\eqref{eq:matrix-residual-inverse} preserves the global affine
bound~\eqref{eq:main-affine-bound} with $\delta\ge0$.
Appendix~\ref{app:numerical-methods} specifies the grid-rounding rule used
in the numerical illustrations.

\section{Finite multidimensional reconciliation and score reconstruction}
\label{app:reconciliation}

The goal of this appendix is to define Bob's finite-alphabet
reconciliation message $\Mrec$ and establish the three reconciliation
properties used in the paper: (i)~under any isotropic Gaussian reference
law on $Y$, the raw key $Z$ is uniform and independent of $\Mrec$
(used in Section~\ref{sec:operator-goal} to bound the min-entropy before
syndrome leakage); (ii)~whenever Bob's energy check passes and Alice
decodes correctly, her conservative score satisfies $T(X,Y)\le T_{\mathrm{up}}$,
establishing $\mathsf{ok}\subseteq\mathcal A$ in
Section~\ref{v024:03-security-goal:s1}; and (iii)~the quantisation excess
$T_{\mathrm{up}}-T(X,Y)$ is bounded by an explicit margin $b_{\mathrm{rec}}$
used to control honest rejection probability. Section~\ref{app:rec-rotation}
constructs the quantised eight-dimensional rotation and proves
independence (Lemma~\ref{lem:reference-law});
Section~\ref{app:rec-score} bounds the reconstruction error, defines
$T_{\mathrm{up}}$, proves $\mathsf{ok}\subseteq\mathcal A$ and establishes
the excess bound (Lemma~\ref{lem:score-reconstruction}).

\subsection{Quantised eight-dimensional rotation}\label{app:rec-rotation}

With $n\in4\N$, group Bob's record $Y\in\C^n\simeq\R^{2n}$ into
$N_b=n/4$ real eight-dimensional blocks $y^{(b)}\in\R^8$, with norms
$r_b=\|y^{(b)}\|$ and unit directions $v_b=y^{(b)}/r_b$ ($v_b=e_1$ if
$r_b=0$). Partition Bob's uniform raw key $Z\in\{0,1\}^{2n}$ into
eight-bit words $z_b\in\{0,1\}^8$ and set
$u(z_b)=8^{-1/2}((-1)^{z_{b,1}},\ldots,(-1)^{z_{b,8}})$.

Fix eight real orthogonal $8\times8$ matrices $A_0,\ldots,A_7$ satisfying
$A_0=I_8$ and $A_i^TA_j+A_j^TA_i=2\delta_{ij}I_8$ as in
Ref.~\cite[Sec.~V.B and Lemma~4]{MD}. For any $\vartheta\in\R^8$, the
linear combination $R_\vartheta=\sum_{i=0}^7\vartheta_iA_i$ satisfies
\begin{align}\label{eq:rotation-norm}
 R_\vartheta^TR_\vartheta&=\|\vartheta\|^2I_8.
\end{align}
For each block $b$, define $\theta_{b,i}=u(z_b)^TA_iv_b$ ($0\le i\le7$)
and $\theta_b=(\theta_{b,0},\ldots,\theta_{b,7})$. By
Ref.~\cite[Lemma~4]{MD}, $\|\theta_b\|=1$, $R_{\theta_b}v_b=u(z_b)$,
$v_b=R_{\theta_b}^Tu(z_b)$, and for fixed $u(z_b)$ the map
$v_b\mapsto\theta_b$ is orthogonal.

Fix a radial step $\Delta_r>0$, an integer directional resolution $J\ge1$,
and a radial cap $r_{\max}\ge\sqrt{nB_+}$ that is an integer multiple of
$\Delta_r$. Bob's finite reconciliation announcement $\Mrec$ consists of
the quantised radii and rotation coefficients
\begin{align}\label{eq:rec-quantisation}
 \widehat r_b&=\Delta_r\left\lfloor\frac{\min(r_b,r_{\max})}{\Delta_r}\right\rfloor,
 &\widehat\theta_{b,i}&=J^{-1}\lfloor J\theta_{b,i}\rfloor
 \qquad(1\le b\le N_b,\ 0\le i\le7).
\end{align}
Given a decoded candidate $\widehat Z=(\widehat z_1,\ldots,\widehat z_{N_b})$,
Alice reconstructs $\widehat Y\in\C^n$ blockwise by
$\widehat y^{(b)}=\widehat r_b R_{\widehat\theta_b}^Tu(\widehat z_b)$.

\begin{lemma}[Independence of the target and announcement]\label{lem:reference-law}
Let $\mathcal K$ be the classical stochastic map sending $Y$ to
$(Z,\Mrec)$ before Bob's norm test, and let $u_Z=2^{-2n}I_Z$ be the
uniform state on $\{0,1\}^{2n}$. For every isotropic complex Gaussian
density $\gamma_s$ ($s>0$), there is a law $q_{\Mrec}^s$ such that
$\mathcal K(\gamma_s)=u_Z\otimes q_{\Mrec}^s$.
\end{lemma}
\begin{proof}
Under $\gamma_s$, the blocks $y^{(b)}$ are independent isotropic real
Gaussian vectors, so each norm $r_b$ is independent of its uniformly
distributed direction $v_b$. For fixed $u(z_b)$, the orthogonality of
$v_b\mapsto\theta_b$ implies that $\theta_b$ is uniform on the unit
sphere independently of $z_b$~\cite[Sec.~V.C]{MD}. Adjoining $r_b$,
applying the deterministic quantisers~\eqref{eq:rec-quantisation} and
taking the product over blocks yields $\mathcal K(\gamma_s)=u_Z\otimes q_{\Mrec}^s$.
\end{proof}

\subsection{Reconstruction error and conservative upper score}\label{app:rec-score}

On the correct-guess branch $\widehat Z=Z$ passing Bob's norm test
$\|Y\|^2\le nB_+$, no block radius is clipped since $r_b\le\sqrt{nB_+}\le r_{\max}$.
Thus $0\le r_b-\widehat r_b<\Delta_r$ and $\|\theta_b-\widehat\theta_b\|\le\sqrt8/J$.
By~\eqref{eq:rotation-norm},
\[
 \|y^{(b)}-\widehat y^{(b)}\|
 \le(r_b-\widehat r_b)+\widehat r_b\|R_{\theta_b-\widehat\theta_b}\|_{\mathrm{op}}
 \le\Delta_r+r_b\frac{\sqrt8}{J}.
\]
Taking the Euclidean norm over all $N_b=n/4$ blocks with
$\sum_b r_b^2=\|Y\|^2\le nB_+$ gives
\begin{align}\label{eq:reconstruction-error}
 \|Y-\widehat Y\|&\le D_{\mathrm{rec}}
 :=\sqrt{N_b}\,\Delta_r+\sqrt{nB_+}\frac{\sqrt8}{J}
 =\sqrt n\left(\frac{\Delta_r}{2}+\frac{\sqrt{8B_+}}{J}\right).
\end{align}
Consequently, $e_B=\|Y\|^2/n$ is bounded above by $e_{B,\mathrm{upper}}$,
and the real and imaginary parts of $X^\dagger Y/n$ differ from those of
$e_{\mathrm{centre}}=X^\dagger\widehat Y/n$ by at most $\eps_{\mathrm{rec}}$, where
\begin{align}\label{eq:main-interval-definitions}
 e_{B,\mathrm{upper}}&=\frac1n\sum_{b=1}^{N_b}(\widehat r_b+\Delta_r)^2,
 &e_{\mathrm{centre}}&=\frac{X^\dagger\widehat Y}{n},
 &\eps_{\mathrm{rec}}&=\frac{\|X\|D_{\mathrm{rec}}}{n}.
\end{align}
Alice's conservative upper score is
\begin{align}\label{eq:upper-score}
 T_{\mathrm{up}}
 =(\delta+|a|^2)e_A+e_{B,\mathrm{upper}}
  -2\Rea(\bar a e_{\mathrm{centre}})
  +2\bigl(|\Rea a|+|\Ima a|\bigr)\eps_{\mathrm{rec}}.
\end{align}
Since $T(X,Y)=(\delta+|a|^2)e_A+e_B-2\Rea(\bar a X^\dagger Y/n)$ and
$\bigl|\Rea\bigl(\bar a(X^\dagger Y/n-e_{\mathrm{centre}})\bigr)\bigr|
\le(|\Rea a|+|\Ima a|)\eps_{\mathrm{rec}}$, we have
$T(X,Y)\le T_{\mathrm{up}}$ whenever $e_B\le B_+$ and $\widehat Z=Z$.
Together with Alice's checks $e_A\le A_+$ and $T_{\mathrm{up}}\le\tau$,
this proves the inclusion used in Section~\ref{sec:security-goal}:
\begin{align}\label{eq:good-acceptance}
 \mathsf{ok}=\mathsf{acc}\cap\{\widehat Z=Z\}
 \subseteq\{(X,Y)\in\mathcal A\}.
\end{align}

\begin{lemma}[Reconstruction excess in the score]\label{lem:score-reconstruction}
When $\widehat Z=Z$, $e_A\le A_+$ and $e_B\le B_+$,
\begin{align}\label{eq:score-reconstruction}
 0\le T_{\mathrm{up}}-T(X,Y)\le b_{\mathrm{rec}}
 :=\Delta_r\sqrt{B_+}+\frac{\Delta_r^2}{4}
  +4\bigl(|\Rea a|+|\Ima a|\bigr)\sqrt{A_+}
   \left(\frac{\Delta_r}{2}+\frac{\sqrt{8B_+}}{J}\right).
\end{align}
\end{lemma}
\begin{proof}
Since $0\le r_b-\widehat r_b<\Delta_r$ and $N_b=n/4$, Cauchy--Schwarz
gives
$0\le e_{B,\mathrm{upper}}-e_B\le n^{-1}\sum_b(2\Delta_r r_b+\Delta_r^2)
\le\Delta_r\sqrt{B_+}+\Delta_r^2/4$.
Likewise $\eps_{\mathrm{rec}}\le\sqrt{A_+}(\Delta_r/2+\sqrt{8B_+}/J)$,
and the correlation discrepancy plus its interval margin contributes at
most $4(|\Rea a|+|\Ima a|)\eps_{\mathrm{rec}}$. Summing both terms
yields~\eqref{eq:score-reconstruction}.
\end{proof}

\section{Photon cutoff, virtual recovery and truncated Gaussian frame}
\label{app:energy}\label{app:finite-frame}\label{app:formulas}

The goal of this appendix is to supply the optical and
representation-theoretic ingredients used in
Section~\ref{sec:proof-strategy} to build the Gaussian de Finetti
expansion and return to the original records. Section~\ref{app:constants}
defines the explicit cutoff tail $q$ and reduction coefficient $\cDF$
entering Theorem~\ref{thm:security}; Section~\ref{app:cutoff-proof} proves
the $2\sqrt q$ trace-norm error for truncating the $2n$ modes to at most
$K$ photons; Section~\ref{app:recovery} justifies the finite virtual twirl,
extends the purification recovery map $\widehat{\mathcal R}$ to all of
$E_0$, and verifies coordinate inversion; Section~\ref{app:frame-proof}
derives the truncated $SU(2,2)$ Gaussian frame bound and dual-frame
expansion~\eqref{eq:sketch-frame} (Lemma~\ref{lem:finite-frame}); and
Section~\ref{app:scaling} checks that the resulting finite-size penalties
per signal vanish asymptotically.

\subsection{Explicit reduction constants}\label{app:constants}

Fix $n\in4\N$ ($n\ge4$), energy caps $A_+,B_+>0$, an integer photon
cutoff $K\ge0$, a frame parameter $0<\eta<1$, and tail parameters $t>0$
and $0<u<n/2$. Set $R=n(A_++B_+)$ and let $I_\eta(a_0,b_0)$ be the
regularised incomplete beta function~\cite[Sec.~8.17]{DLMF}. Define the
truncated frame mass $\mathfrak m_{n,\eta}$, tail prefactor $B_{n,K}$,
frame loss $\epsDF$, reduction coefficient $\cDF$ and energy-tail
probability $q$ by
\begin{align}\label{eq:df-constants}
 \begin{aligned}
 \mathfrak m_{n,\eta}&=\frac{(n-1)(n-2)^2(n-3)}{12}
                  \left(\frac\eta{1-\eta}\right)^4,
 &B_{n,K}&=\frac{(K+1)(n+K-1)^2(n+K-2)^2}{(n-1)(n-3)},\\
 \epsDF&=B_{n,K}\,[1-I_\eta(K+1,n-3)],
 &\cDF&=\frac{\mathfrak m_{n,\eta}}{1-\epsDF},
 \end{aligned}
\end{align}
and
\begin{align}\label{eq:energy-tail-q}
 q&=\Prob\{\mathrm{Gamma}(2n+K+1,1)\le R\}
   =\frac{1}{(2n+K)!}\int_0^R s^{2n+K}e^{-s}\,ds,
\end{align}
where $\mathrm{Gamma}(k,1)$ denotes the Gamma law of shape $k$ and unit
scale, and admissibility requires $\epsDF<1$.

\subsection{Photon-cutoff error}\label{app:cutoff-proof}

Let $\mathcal H_n=\Fock(\C_A^n\oplus\C_B^n)$ be the $2n$-mode optical Fock space,
$E$ Eve's separable Hilbert space, and $\rho=\rho_{ABE}\ge0$ a
trace-class operator on $\mathcal H_n\otimes E$ with $\Tr\rho\le1$. Let $P_K$
project onto at most $K$ photons in $\mathcal H_n$, and set
$\rho_{ABE}^{\le K}=(P_K\otimes I_E)\rho(P_K\otimes I_E)$.

On $d$ optical modes, define the energy-ball effect
$Q_R=\int_{\|\alpha\|^2\le R}[\alpha]\,d^{2d}\alpha/\pi^d$. Integrating
the number-state expansion of coherent states~\cite[Eq.~(29)]{Weedbrook12}
over angles and radius diagonalises $Q_R$ on the total-photon-$j$ sector
as $Q_R=q_j(R)I$ with $q_j(R)=\Prob\{\mathrm{Gamma}(d+j,1)\le R\}$.
Because $q_j(R)$ is nonincreasing in $j$, the projector $P_K^{(d)}$ onto
at most $K$ photons satisfies
\begin{align}\label{eq:high-energy-effect}
 (I-P_K^{(d)})Q_R(I-P_K^{(d)})&\le q_{K+1}(R)(I-P_K^{(d)}).
\end{align}

Specialise to $d=2n$, so $q_{K+1}(R)=q$. For a measurable weight
$0\le w(\alpha)\le\boldsymbol1_{\|\alpha\|^2\le R}$, write
$\mathcal M_w(S)(\alpha)=\pi^{-2n}w(\alpha)(\bra\alpha\otimes I_E)S(\ket\alpha\otimes I_E)$.
Set $P=P_K\otimes I_E$, $A_P=(I+P)/2$ and $C_P=I-P$, and let
$m_A(\alpha)=\Tr\mathcal M_w(A_P\rho A_P^\dagger)(\alpha)$ and
$m_C(\alpha)=\Tr\mathcal M_w(C_P\rho C_P^\dagger)(\alpha)$. Applying the
identity $\rho-P\rho P=A_P\rho C_P^\dagger+C_P\rho A_P^\dagger$ to a
purification of $\rho$, the rank-one trace-norm identity and contractivity
of partial trace~\cite[Eqs.~(1.181)--(1.183)]{Watrous18} yield
$\|\mathcal M_w(\rho)(\alpha)-\mathcal M_w(P\rho P)(\alpha)\|_1
\le 2\sqrt{m_A(\alpha)m_C(\alpha)}$. By Cauchy--Schwarz,
\begin{align}\label{eq:energy}
 \int\|\mathcal M_w(\rho)(\alpha)-\mathcal M_w(P\rho P)(\alpha)\|_1\,d^{4n}\alpha
 &\le 2\sqrt{\left(\int m_A\right)\left(\int m_C\right)}
 \le 2\sqrt q,
\end{align}
since $\int m_A\le\Tr(A_P\rho A_P^\dagger)\le1$ by coherent-state
resolution ($0\le A_P\le I$, $\Tr\rho\le1$) and $\int m_C\le q\Tr\rho\le q$
by~\eqref{eq:high-energy-effect}.
Taking $w=\boldsymbol1_{\mathcal A}$ (since $(X,Y)\in\mathcal A$ implies
$\|\alpha\|^2\le n(A_++B_+)=R$) under the measure-preserving
correspondence $\alpha\leftrightarrow(X,\bar Y)$ gives
$\|\rho_{XYE}^{\mathcal A}-\rho_{XYE}^{\le K,\mathcal A}\|_1\le 2\sqrt q$.

\subsection{Finite virtual twirl, projected recovery and coordinate inversion}
\label{app:recovery}\label{app:projected-recovery}

Let $\mathcal H_n^{\le K}=P_K\mathcal H_n$ be the at-most-$K$-photon subspace of
$\mathcal H_n$, let $E_0=\overline{\mathcal H_n}$ be its conjugate copy,
let $\overline{\mathcal H_n^{\le K}}\subset E_0$ be the corresponding
at-most-$K$-photon subspace spanned by the conjugate occupation states
$|\bar l\rangle$ with at most $K$ photons, and let
$V:\overline{\mathcal H_n^{\le K}}\hookrightarrow E_0$ be the isometric inclusion.
For $U\in U(n)$, $W_U=V_U^A\otimes V_{\bar U}^B$ commutes with $P_K$.
Because $\mathcal B(\mathcal H_n^{\le K})$ is finite dimensional, Carath\'eodory's
theorem~\cite[Theorem~1.9]{Watrous18} represents Haar averaging on
$\mathcal H_n^{\le K}$ by a finite probability ensemble $(p_j,U_j)_{j\in\mathfrak T}$:
$\int W_UOW_U^\dagger\,dU=\sum_{j\in\mathfrak T}p_jW_{U_j}OW_{U_j}^\dagger$
for all $O\in\mathcal B(\mathcal H_n^{\le K})$, and hence on $\mathcal H_n^{\le K}\otimes E$
by tensoring with $\id_E$.

Forming the flagged extension $\widehat\rho_{ABE\mathfrak T}$ and the
canonical purification $|\Psi\rangle_{ABE_0}=\operatorname{vec}\sqrt{\widehat\rho_{AB}}$
of Section~\ref{sec:proof-strategy}, standard vectorisation
identities~\cite[Eqs.~(1.132)--(1.134)]{Watrous18} confirm that
$|\Psi\rangle$ is supported on $\mathcal H_n^{\le K}\otimes\overline{\mathcal H_n^{\le K}}$
(total photon number at most $2K$), satisfies
$\langle\Psi|\Psi\rangle=\Tr\rho_{ABE}^{\le K}\le1$, and is invariant
under $W_U\otimes\overline{W_U}$.

Since $[\Psi]_{AB\overline{\mathcal H_n^{\le K}}}$ and $\widehat\rho_{ABE\mathfrak T}$
share the marginal $\widehat\rho_{AB}$, there is a completely positive,
trace-nonincreasing map
$\mathcal R:\mathcal T_1(\overline{\mathcal H_n^{\le K}})\to\mathcal T_1(E\otimes\C^{\mathfrak T})$
with classical flag output satisfying
$(\id_{AB}\otimes\mathcal R)([\Psi]_{AB\overline{\mathcal H_n^{\le K}}})=\widehat\rho_{ABE\mathfrak T}$:
take $\mathcal R=0$ if $\rho_{ABE}^{\le K}=0$, and otherwise purify the
flagged trace-class extension $\widehat\rho_{ABE\mathfrak T}$ on a
separable ancilla $E'$, map the finite-rank Schmidt support of
$\widehat\rho_{AB}$ in $\overline{\mathcal H_n^{\le K}}$ isometrically
onto the corresponding Schmidt vectors in $E\otimes\C^{\mathfrak T}\otimes E'$
(extending by zero on its orthogonal complement), and trace out $E'$
followed by flag dephasing. Because the Gaussian vectors in the frame
below need not lie in $\overline{\mathcal H_n^{\le K}}$, extend recovery to all
of $\mathcal T_1(E_0)$ by
\begin{align}\label{eq:recovery}
 \widehat{\mathcal R}(T)&=\mathcal R(V^\dagger T V).
\end{align}
Then $\widehat{\mathcal R}$ is completely positive and trace
nonincreasing, agrees with $\mathcal R$ on $\overline{\mathcal H_n^{\le K}}$
(hence $(\id_{AB}\otimes\widehat{\mathcal R})([\Psi]_{ABE_0})=\widehat\rho_{ABE\mathfrak T}$),
and commutes with measurement on $AB$.

To return from the measured purification $\Psi_{XYE_0}^{\mathcal A}$ and
its approximation $\widetilde\Psi_{XYE_0}^{\mathcal A}$ (with density
$[w_\Psi(x,y)]$) to the original records, decompose
$\widehat{\mathcal R}([w_\Psi(x,y)])=\bigoplus_j B_j(x,y)$ and
$\widehat{\mathcal R}(\rho_{E_0}^\Lambda)=\bigoplus_j\sigma_{\Lambda,j}$
across the flag register $\mathfrak T$, and set
$\widetilde\rho_E(x,y)=\sum_j B_j(U_jx,U_jy)$ and
$\sigma'_{\Lambda,E}=\sum_j\sigma_{\Lambda,j}=\Tr_{\mathfrak T}\widehat{\mathcal R}(\rho_{E_0}^\Lambda)$.
Because heterodyne outcomes rotate with the state and $\mathcal A$ is
$U(n)$-invariant, the $j$th flag block of $\widehat\rho_{XYE\mathfrak T}^{\mathcal A}$
is $p_j\rho_E^{\le K,\mathcal A}(U_j^\dagger x,U_j^\dagger y)$. The
unit-Jacobian substitution $(x,y)\mapsto(U_jx,U_jy)$ and summation over
$j$ therefore recover $\rho_{XYE}^{\le K,\mathcal A}$ exactly without
increasing trace distance, while $\gamma_{s_\Lambda}(U_jy)=\gamma_{s_\Lambda}(y)$
preserves the Gaussian reference with $\Tr\sigma'_{\Lambda,E}\le1$.

\subsection{Truncated \texorpdfstring{$SU(2,2)$}{SU(2,2)} Gaussian frame and dual expansion}
\label{app:frame-proof}

The underlying $SU(2,2)$ Gaussian de Finetti theorem is proved in
Refs.~\cite{GD,SU}; here we recall its three structural ingredients and
derive the finite-truncation dual-frame expansion~\eqref{eq:reconstruction}
with explicit constant $\cDF$ needed at the amplitude level in
Section~\ref{sec:proof-strategy}. Regroup the four mode species
$(A,B,A',B')$ of $\mathcal H_n\otimes E_0$ (where $A',B'$ are the
auxiliary copies in $E_0$) into banks $(A,B')$ and $(B,A')$, which
transform under $U$ and $\bar U$ respectively. We recall three facts from
Refs.~\cite{SU,GD}:
\begin{itemize}[leftmargin=*,itemsep=2pt,topsep=3pt]
\item By Ref.~\cite[Theorem~1]{SU}, the $(W_U\otimes\overline{W_U})$-invariant
subspace $\mathcal P_n=\overline{\bigoplus_{k\ge0}\mathcal P_{n,k}}$
decomposes into pair-degree sectors $\mathcal P_{n,k}$ of total photon
number $2k$, with orthogonal projectors $\Pi_k$. In particular,
$|\Psi\rangle$ lies in
$\mathcal S_K=\bigoplus_{k=0}^K\mathcal P_{n,k}=\operatorname{ran}\Pi_{\le K}$.
\item By Ref.~\cite[Theorem~3, Remark~17 and Lemma~19]{SU}, the $SU(2,2)$
coherent states $|\phi_\Lambda\rangle=|\Lambda\rangle^{\otimes n}$
($\Lambda\in\D$) resolve the identity on $\mathcal P_n$ with respect to
$d\mu_n(\Lambda)=\pi^{-4}a_n\det(I_2-\Lambda\Lambda^\dagger)^{-4}d^8\Lambda$,
where $a_n=(n-1)(n-2)^2(n-3)$:
$\int_{\D}[\phi_\Lambda]\,d\mu_n(\Lambda)=I_{\mathcal P_n}$.
\item By Ref.~\cite[Supplement, Theorem~11, Lemma~12 and Theorem~16]{GD},
on the unordered squared singular values $x,y\in[0,1)$ of $\Lambda$,
$\mu_n$ has radial density $\frac{a_n(x-y)^2}{2(1-x)^4(1-y)^4}\,dx\,dy$,
the truncated domain $\D_\eta=\{\Lambda\in\D:\Lambda\Lambda^\dagger\preceq\eta I_2\}$
has total mass $\mu_n(\D_\eta)=\mathfrak m_{n,\eta}$, and
\begin{align}\label{eq:ff-degree}
 p_k(x,y):=\|\Pi_k|\phi_\Lambda\rangle\|^2
 =(1-x)^n(1-y)^n\sum_{j=0}^k\binom{n+j-1}{j}\binom{n+k-j-1}{k-j}x^jy^{k-j}.
\end{align}
\end{itemize}

Define $A_\eta=\int_{\D_\eta}[\phi_\Lambda]\,d\mu_n(\Lambda)$ and the
normalised frame state $\tau_\eta=A_\eta/\mathfrak m_{n,\eta}
=\int_{\D_\eta}[\phi_\Lambda]\,d\nu_\eta(\Lambda)$, where
$d\nu_\eta=\mathfrak m_{n,\eta}^{-1}\boldsymbol1_{\D_\eta}\,d\mu_n$ is a
probability measure. Phase averaging $\Lambda\mapsto e^{i\theta}\Lambda$
eliminates cross-terms between distinct pair degrees, so $A_\eta$ and
$\tau_\eta$ commute with every $\Pi_k$ (hence with $\Pi_{\le K}$).

To bound the omitted integral $I_{\mathcal P_n}-A_\eta\ge0$ on $\mathcal P_{n,k}$
($k\le K$), use $\boldsymbol1_{\D\setminus\D_\eta}\le\boldsymbol1_{x>\eta}+\boldsymbol1_{y>\eta}$,
symmetry in $(x,y)$ and $(x-y)^2\le1$. Integrating~\eqref{eq:ff-degree}
against the radial density and applying the beta-function identity
$\binom{n+j-1}{j}B(j+1,n-3)=(n+j-1)(n+j-2)/[(n-1)(n-2)(n-3)]$ gives
\begin{align*}
 \Tr\bigl[\Pi_k(I_{\mathcal P_n}-A_\eta)\Pi_k\bigr]
 &\le\frac{1}{(n-1)(n-3)}\sum_{j=0}^k
  (n+j-1)(n+j-2)\\
 &\qquad\cdot(n+k-j-1)(n+k-j-2)\,[1-I_\eta(j+1,n-3)].
\end{align*}
By the beta--binomial identity~\cite[Eq.~(8.17.5)]{DLMF},
\begin{align}\label{eq:beta-binomial}
 1-I_\eta(K+1,n-3)&=\Prob\{\mathrm{Bin}(n+K-3,\eta)\le K\},
\end{align}
which is nondecreasing in $K$. Since $j\le k\le K$ and $k-j\le K$,
bounding each polynomial factor separately by $(n+K-1)(n+K-2)$, using
monotonicity of $1-I_\eta(j+1,n-3)$ in $j$, and summing over the
$k+1\le K+1$ terms yields
$\|\Pi_k(I_{\mathcal P_n}-A_\eta)\Pi_k\|_{\mathrm{op}}\le\Tr[\Pi_k(I_{\mathcal P_n}-A_\eta)\Pi_k]\le\epsDF$.
Since $A_\eta$ preserves each sector $\mathcal P_{n,k}$, summing over
$k\le K$ gives $A_\eta\ge(1-\epsDF)\Pi_{\le K}$, and dividing by
$\mathfrak m_{n,\eta}$ proves the frame bound below.

\begin{lemma}[Gaussian expansion of the purification]\label{lem:finite-frame}
For $n\ge4$, $K\ge0$, $0<\eta<1$ and $\epsDF<1$,
\begin{align}\label{eq:frame-bound}
 \tau_\eta\Pi_{\le K}&=\Pi_{\le K}\tau_\eta,
 &\Pi_{\le K}&\le\cDF\tau_\eta.
\end{align}
Every $|\Psi\rangle\in\mathcal S_K$ admits the canonical dual-frame
expansion~\cite[Sec.~2]{AAG93}
\begin{align}\label{eq:reconstruction}
 |\Psi\rangle&=\int_{\D_\eta} a_\Psi(\Lambda)|\phi_\Lambda\rangle\,d\nu_\eta(\Lambda),
 &\int_{\D_\eta}|a_\Psi(\Lambda)|^2\,d\nu_\eta(\Lambda)&\le\cDF\langle\Psi|\Psi\rangle,
\end{align}
with $T_K=\tau_\eta|_{\mathcal S_K}$, $|h\rangle=T_K^{-1}|\Psi\rangle\in\mathcal S_K$
and $a_\Psi(\Lambda)=\langle\phi_\Lambda|h\rangle$.
\end{lemma}
\begin{proof}
By~\eqref{eq:frame-bound}, $T_K\ge\cDF^{-1}I_{\mathcal S_K}$ is
invertible on the finite-dimensional space $\mathcal S_K$. Because
$\tau_\eta$ commutes with $\Pi_{\le K}$, the full-space operator obeys
$\tau_\eta|h\rangle=T_K|h\rangle=|\Psi\rangle$, which expands directly
to~\eqref{eq:reconstruction}. Finally,
$\int|a_\Psi|^2\,d\nu_\eta=\langle h|\tau_\eta|h\rangle
=\langle\Psi|T_K^{-1}|\Psi\rangle\le\cDF\langle\Psi|\Psi\rangle$.
\end{proof}

\subsection{Asymptotic scaling}\label{app:scaling}

Consider a sequence of protocol designs with bounded energy caps
$A_+(n)+B_+(n)\to a_\infty$, photon cutoff $K/n\to\kappa>\max\{0,a_\infty-2\}$
and fixed frame cutoff $\eta\in(\kappa/(1+\kappa),1)$. Then
$R/(2n+K+1)\to a_\infty/(2+\kappa)<1$ and
$K/(n+K-3)\to\kappa/(1+\kappa)<\eta$, so the Gamma and binomial Chernoff
bounds~\eqref{eq:curve-tail-bounds} make both $q$ and $\epsDF$
exponentially small in $n$ (since $B_{n,K}$ is polynomial), while
$\mathfrak m_{n,\eta}=O(n^4)$ gives $\cDF=O(n^4)$. Choosing
$t,u\ge(4+\eps_{\mathrm{sc}})\ln n$ (for any fixed $\eps_{\mathrm{sc}}>0$)
with $t,u=O(\log n)$ ensures $u<n/2$ eventually, drives
$\cDF\max\{2e^{-t},e^{-u}\}\to0$, and gives
$\Deltafin/n=O(\sqrt{(\log n)/n})$ and $(\log_2\cDF)/n=O((\log n)/n)$.
For bounded score parameter $a$, taking $\Delta_r=o(n^{-1/2})$ and
$J/\sqrt n\to\infty$ with $r_{\max}\ge\sqrt{nB_+}$ simultaneously sends
the reconstruction error $b_{\mathrm{rec}}$ in~\eqref{eq:score-reconstruction}
to zero.

\section{Concentration and non-commuting Gaussian filtering}
\label{app:concentration}\label{sec:gaussian}

The goal of this appendix is to prove the three concentration and
disturbance bounds used to construct and control the smoothed Gaussian
components $|w_\Lambda\rangle$ in Sections~\ref{rev:score-event}
and~\ref{sec:gaussian-smoothing}. Section~\ref{app:score-conc} proves the
two-sided concentration inequality for the quadratic score $T(X,Y)$ under
any Gaussian law $\Prob_g$ (Lemma~\ref{lem:quadratic-score}), which
controls both the acceptance probability outside $\Gamma$ and honest
statistical rejection; Section~\ref{app:thermal-conc} proves a concentration inequality
uniform in the mean photon numbers for the negative log-eigenvalues of
arbitrary products of thermal modes
(Lemma~\ref{lem:thermal-concentration}), which determines the spectral
filter thresholds $\alpha$ and $\beta$; and Section~\ref{app:filter-dist}
uses those tails to bound the integrated squared-amplitude error of the
two non-commuting filters $F_\Lambda$ and $G_{\Lambda,y}$ by $2e^{-t}$
(Lemma~\ref{lem:averaged-disturbance} and
Corollary~\ref{lem:gaussian-component}).

\subsection{Score concentration}\label{app:score-conc}

\begin{lemma}[Concentration of the score]\label{lem:quadratic-score}
For $g\in\mathcal G$, let $\Prob_g$ be the law of $n$ independent
Gaussian record pairs with moment matrix $\Sigma(g)$, let
$M\succeq0$ be a nonzero $2\times2$ Hermitian matrix, and set
$T=\Tr(M\widehat\Sigma)$ and $\mu_g=\Tr(M\Sigma(g))$. With
$\kappa_-(u)=1-\sqrt{2u/n}$ ($0<u<n/2$) and
$\kappa_+(v)=1+\sqrt{2v/n}+v/n$ ($v>0$),
\begin{align}\label{eq:quadratic-tails}
 \Prob_g\{T<\mu_g\kappa_-(u)\}&\le e^{-u},
 &\Prob_g\{T>\mu_g\kappa_+(v)\}&\le e^{-v}.
\end{align}
\end{lemma}
\begin{proof}
Let $\lambda_1,\lambda_2\ge0$ be the eigenvalues of
$\Sigma(g)^{1/2}M\Sigma(g)^{1/2}$; then $\mu_g=\lambda_1+\lambda_2>0$,
and $n(T-\mu_g)$ is a sum of independent centred real $\chi^2_1$
variables with each weight $\lambda_j/2$ repeated $2n$ times. The weight
vector $\boldsymbol\omega$ obeys
$\|\boldsymbol\omega\|_2^2=n(\lambda_1^2+\lambda_2^2)/2\le n\mu_g^2/2$
and $\|\boldsymbol\omega\|_\infty\le\mu_g/2$. Substituting these bounds
into the Laurent--Massart inequality~\cite[Lemma~1]{LaurentMassart00}
and dividing by $n$ gives~\eqref{eq:quadratic-tails}.
\end{proof}

\subsection{Uniform concentration of thermal surprisals}\label{app:thermal-conc}

For a single thermal mode with geometric parameter $\varrho\in(0,1)$ and
eigenvalue probabilities $p_k=(1-\varrho)\varrho^k$ ($k\ge0$), let
$\mathsf N$ have law $(p_k)$ and define the negative log-probability
(surprisal)
$\mathsf J=-\ln p_{\mathsf N}=-\ln(1-\varrho)-\mathsf N\ln\varrho$,
whose mean is the entropy in nats
$S_{\mathrm{th}}(\varrho)=-\ln(1-\varrho)-\varrho(\ln\varrho)/(1-\varrho)$.
For the vacuum $\varrho=0$, set $\mathsf J=S_{\mathrm{th}}(0)=0$.

\begin{lemma}[Thermal concentration]\label{lem:thermal-concentration}
For $N\ge1$ independent thermal modes with parameters
$\varrho_1,\ldots,\varrho_N\in[0,1)$, let
$J_{\mathrm{tot}}=\sum_{i=1}^N\mathsf J_i$ and
$S_{\mathrm{tot}}=\sum_{i=1}^N S_{\mathrm{th}}(\varrho_i)$. For every $t>0$,
\begin{align}\label{eq:thermal-tail}
 \Prob\{J_{\mathrm{tot}}-S_{\mathrm{tot}}>\sqrt{2Nt}+t\}&\le e^{-t},
 &\Prob\{S_{\mathrm{tot}}-J_{\mathrm{tot}}>\sqrt{2Nt}\}&\le e^{-t}.
\end{align}
\end{lemma}
\begin{proof}
For $\varrho\in(0,1)$, set $a_{\mathrm{th}}=-\ln\varrho>0$. The
cumulant-generating function
$f_\varrho(z)=\ln\E e^{z(\mathsf J-S_{\mathrm{th}}(\varrho))}$ ($z<1$)
satisfies $f_\varrho(0)=f'_\varrho(0)=0$ and
\[
 f''_\varrho(z)=\frac{a_{\mathrm{th}}^2}{4\sinh^2((1-z)a_{\mathrm{th}}/2)}
 \le\frac{1}{(1-z)^2}\qquad(z<1),
\]
using $\sinh u\ge u$ for $u>0$. Integrating twice from $0$ yields
$f_\varrho(z)\le z^2/[2(1-z)]$ for $0\le z<1$ and $f_\varrho(z)\le z^2/2$
for $z\le0$, uniformly in $\varrho\in(0,1)$; the same bounds hold
trivially for $\varrho=0$. Summing over $N$ independent modes multiplies
both bounds by $N$, and the standard exponential-moment tail
inversion~\cite[Sec.~4.1]{LaurentMassart00} gives~\eqref{eq:thermal-tail}.
\end{proof}

\subsection{Disturbance of the non-commuting spectral filters}\label{app:filter-dist}

For a fixed Gaussian component $\Lambda\in\D$, let
$F=F_\Lambda=f_\alpha(\rho_{E_0}^\Lambda)$ and
$G_y=G_{\Lambda,y}=g_\beta(\rho_{E_0\mid y}^\Lambda)$ be the positive
contractions defined in Section~\ref{sec:gaussian-smoothing}, with
thresholds
$\alpha=2^{-S(\rho_{E_0}^\Lambda)}e^{-2\sqrt{nt}-t}$ and
$\beta=2^{-S(\rho_{E_0\mid y}^\Lambda)}e^{\sqrt{2nt}}$ ($t>0$).

\begin{lemma}[Error from the two filters]\label{lem:averaged-disturbance}
For every $\Lambda\in\D$ and $t>0$,
\begin{align}\label{eq:thermal-losses}
 \Tr[(I-F^2)\rho_{E_0}^\Lambda]&\le e^{-t},
 &\Tr[(I-G_y^2)\rho_{E_0\mid y}^\Lambda]&\le e^{-t},
\end{align}
and
\begin{align}\label{eq:filter-disturbance}
 \int\bigl\||v_\Lambda^0(x,y)\rangle-FG_y|v_\Lambda^0(x,y)\rangle\bigr\|^2\,dx\,dy
 &\le 2e^{-t}.
\end{align}
\end{lemma}
\begin{proof}
By Appendix~\ref{app:optics}, $\rho_{E_0}^\Lambda$ has the same positive
spectrum (with multiplicities) as $2n$ thermal modes and
$\rho_{E_0\mid y}^\Lambda$ has the same positive spectrum as $n$ thermal
modes (independent of $y$). Because
$0\le 1-f_\alpha(s)^2\le\boldsymbol1_{s<\alpha}$ and
$0\le 1-g_\beta(s)^2\le\boldsymbol1_{s>\beta}$, applying
Lemma~\ref{lem:thermal-concentration} with $N=2n$ (upper surprisal tail)
and $N=n$ (lower surprisal tail) gives~\eqref{eq:thermal-losses}.

For fixed $y$, set
$M_y=\Tr(FG_y\rho_{E_0\mid y}^\Lambda G_yF)
=\Tr(F^2G_y^2\rho_{E_0\mid y}^\Lambda)$. Since $G_y$ commutes with
$\rho_{E_0\mid y}^\Lambda$, the product $G_y\rho_{E_0\mid y}^\Lambda$ is
positive semidefinite, so $\Tr(FG_y\rho_{E_0\mid y}^\Lambda)$ is real;
using $0\le F^2\le F\le I$ and $0\le G_y^2\le G_y\le I$ then gives
\[
 \Rea\Tr(FG_y\rho_{E_0\mid y}^\Lambda)
 =\Tr(FG_y\rho_{E_0\mid y}^\Lambda)
 \ge\Tr(FG_y^2\rho_{E_0\mid y}^\Lambda)
 \ge\Tr(F^2G_y^2\rho_{E_0\mid y}^\Lambda)=M_y.
\]
Expanding the squared norm and integrating over $x$ using
$\int[v_\Lambda^0(x,y)]\,dx=\gamma_{s_\Lambda}(y)\rho_{E_0\mid y}^\Lambda$
gives
\[
 \int\bigl\||v_\Lambda^0\rangle-FG_y|v_\Lambda^0\rangle\bigr\|^2\,dx
 =\gamma_{s_\Lambda}(y)\bigl(1+M_y-2\Rea\Tr(FG_y\rho_{E_0\mid y}^\Lambda)\bigr)
 \le\gamma_{s_\Lambda}(y)(1-M_y).
\]
Set $\Theta=\int\gamma_{s_\Lambda}(y)G_y\rho_{E_0\mid y}^\Lambda G_y\,dy$.
Since $G_y\rho_{E_0\mid y}^\Lambda G_y\le\rho_{E_0\mid y}^\Lambda$, we
have $\Theta\le\rho_{E_0}^\Lambda$ and
$1-\Tr\Theta=\int\gamma_{s_\Lambda}(y)\Tr[(I-G_y^2)\rho_{E_0\mid y}^\Lambda]\,dy\le e^{-t}$.
Integrating over $y$ therefore yields
\[
 \int\bigl\||v_\Lambda^0\rangle-FG_y|v_\Lambda^0\rangle\bigr\|^2\,dx\,dy
 \le 1-\Tr(F^2\Theta)
 =(1-\Tr\Theta)+\Tr[(I-F^2)\Theta]
 \le 2e^{-t},
\]
where the last step uses $I-F^2\ge0$, $\Theta\le\rho_{E_0}^\Lambda$ and
\eqref{eq:thermal-losses}. Only $G_y\rho_{E_0\mid y}^\Lambda=\rho_{E_0\mid y}^\Lambda G_y$
is used; $F$ and $G_y$ need not commute.
\end{proof}

\begin{corollary}[Component approximation]\label{lem:gaussian-component}
With $|w_\Lambda(x,y)\rangle=FG_y|v_\Lambda(x,y)\rangle$ for
$g(\Lambda)\in\Gamma$ and $|w_\Lambda(x,y)\rangle=0$ for
$g(\Lambda)\notin\Gamma$, every $\Lambda\in\D$ satisfies the two
estimates~\eqref{eq:sketch-component-targets} of
Section~\ref{sec:gaussian-smoothing}.
\end{corollary}
\begin{proof}
For $g(\Lambda)\in\Gamma$, restricting~\eqref{eq:filter-disturbance} to
$\mathcal A$ preserves the disturbance bound $2e^{-t}\le\epsA$, and the
operator bound follows from $F^2\le\rho_{E_0}^\Lambda/\alpha$,
$G_y\rho_{E_0\mid y}^\Lambda G_y\le\beta I$ and $\chi(g(\Lambda))\le\bar\chi$
as shown in Section~\ref{sec:gaussian-smoothing}. For
$g(\Lambda)\notin\Gamma$, the operator bound is trivial and the squared
error is $\Prob_{g(\Lambda)}(\mathcal A)\le e^{-u}\le\epsA$ by
Lemma~\ref{lem:quadratic-score}.
\end{proof}

\section{Numerical model and evaluation}\label{app:numerical-methods}

The goal of this appendix is to specify all channel, reconciliation and
parameter choices needed to reproduce
Figures~\ref{fig:rate-distance}--\ref{fig:rate-noise} and
Table~\ref{tab:loss-budget} from Theorem~\ref{thm:security}.
Section~\ref{app:channel-model} defines the fibre-channel moments and the
eight-dimensional reconciliation capacity used to set the syndrome length
$m$ and asymptotic reference rate $R_\infty$; Section~\ref{app:num-params}
records the elementary Chernoff upper bounds on $q$ and $\epsDF$, the
conservative grid-rounding rule for the tangent score, and the complete
parameter list (Table~\ref{tab:curve-parameters}). A standalone Python
script reproducing Table~\ref{tab:loss-budget}, the $\eps=10^{-80}$
sensitivity check of Section~\ref{sec:discussion} and
Figures~\ref{fig:rate-distance}--\ref{fig:rate-noise} from these formulas
is provided in the accompanying repository
(\url{https://github.com/aleverrier/cvqkd}).

\subsection{Channel model and eight-dimensional reconciliation rate}\label{app:channel-model}

At fibre distance $d\ge0$ (in km) with attenuation $0.2$\,dB/km,
modulation variance $V_A=2\lambda^2/(1-\lambda^2)$ and input-referred
excess quadrature noise $\xi\ge0$, the channel transmittance and design
moments $g_0(d)=(s_{A0},s_{B0},\Rea\zeta_0,\Ima\zeta_0)$ are
\begin{align}\label{eq:v017-design-moments}
 \begin{aligned}
 \eta_{\mathrm{ch}}(d)&=10^{-0.02d},
 &s_{A0}&=1+\frac{V_A}{2},\\
 s_{B0}&=1+\frac{\eta_{\mathrm{ch}}(d)(V_A+\xi)}{2},
 &\zeta_0&=\frac12\sqrt{\eta_{\mathrm{ch}}(d)V_A(V_A+2)}.
 \end{aligned}
\end{align}
Conditional on Bob's outcome $Y$, Alice's outcome obeys
$X=(\bar\zeta_0/s_{B0})Y+N_{\mathrm{cond}}$ with independent circular
Gaussian noise of variance $v_c=s_{A0}-|\zeta_0|^2/s_{B0}$, giving
signal-to-noise ratio
$\mathrm{snr}=|\zeta_0|^2/(s_{B0}v_c)=\eta_{\mathrm{ch}}V_A/(2+\eta_{\mathrm{ch}}\xi)$.
In the ideal reference reconciliation channel conditioned on the exact
eight-dimensional rotation and block radius~\cite{MD,JKL11}, each target
bit in block $b$ sees a binary-input additive Gaussian noise channel of
signal-to-noise ratio $\mathrm{snr}\,W_b/8$, where
$W_b=2\|Y^{(b)}\|^2/s_{B0}\sim\chi^2_8$. Accounting for
finite-announcement and coding losses through the assumed net
reconciliation efficiency $\beta_{\mathrm{net}}=0.90$ (cf.\
Refs.~\cite{MPP22,POP26}),
the information per optical signal, syndrome length and asymptotic
reference rate are
\begin{align}\label{eq:v017-reconciliation-information}
 \begin{aligned}
 I_8(\mathrm{snr})&=2\,\E_{W_b\sim\chi^2_8}C_{\mathrm{bin}}(\mathrm{snr}\,W_b/8),
 &C_{\mathrm{bin}}(s)&=1-\E_{N\sim\mathcal N(0,1)}
   \log_2\!\bigl(1+e^{-2s-2\sqrt{s}\,N}\bigr),\\
 m&=\left\lceil n\bigl(2-\beta_{\mathrm{net}}I_8(\mathrm{snr})\bigr)\right\rceil,
 &R_\infty(d)&=\max\{0,\beta_{\mathrm{net}}I_8(\mathrm{snr}(d))-\chi(g_0(d))\}.
 \end{aligned}
\end{align}

\subsection{Tail bounds, rounding and parameter choices}\label{app:num-params}

Set $s=2n+K+1$, $N=n+K-3$ and $p=K/N$, and write
$D(p\Vert\eta)=p\ln(p/\eta)+(1-p)\ln((1-p)/(1-\eta))$ for the binary
relative entropy in nats. For $0<R<s$, $0<p<\eta<1$ and
$\bar\eps_{\mathrm{dF}}<1$, standard Gamma and binomial Chernoff bounds
combined with~\eqref{eq:beta-binomial} yield the explicit upper bounds
\begin{align}\label{eq:curve-tail-bounds}
 q&\le\bar q=e^{s-R+s\ln(R/s)},
 &\epsDF&\le\bar\eps_{\mathrm{dF}}=B_{n,K}e^{-ND(p\Vert\eta)},
 &C&=\frac{\mathfrak m_{n,\eta}}{1-\bar\eps_{\mathrm{dF}}}\ge\cDF.
\end{align}

The tangent coefficients $(c_*,M_{\mathrm H,*})$ of
Appendix~\ref{app:score-coefficients} are taken at $\Sigma_0=\Sigma(g_0(d))$
for $\xi>0$ and at the interior reference $\Sigma_*=\Sigma_0+n^{-1/2}I_2$
for $\xi=0$. For numerical evaluation, they are rounded conservatively on
a grid of step $h_{\mathrm{grid}}=10^{-12}$: $c_*$ is rounded upward,
each diagonal entry of $M_{\mathrm H,*}$ is rounded upward plus one grid
step, and the real and imaginary parts of $2(M_{\mathrm H,*})_{12}$ are
rounded to the nearest grid point. The increment $M_{\mathrm H}-M_{\mathrm H,*}$ then
has diagonal entries at least $h_{\mathrm{grid}}$ and off-diagonal
modulus at most $h_{\mathrm{grid}}/\sqrt8$, so
$M_{\mathrm H}-M_{\mathrm H,*}\succ0$ and the global Holevo bound is
preserved. Writing $\mu_0=\mu_{g_0}$ for the design mean score, rounding
the weighted threshold $\kappa_{\mathrm H}(\mu_0\kappa_+(14)+b_{\mathrm{rec}})$
upward on the $h_{\mathrm{grid}}$-grid, and then normalising exactly by
$\kappa_{\mathrm H}=(M_{\mathrm H})_{22}$ without a second rounding gives
$M$, $(a,\delta)$ and $\tau$, with $\bar\chi$ rounded upward on the same
grid. By Lemma~\ref{lem:quadratic-score} and
Lemma~\ref{lem:score-reconstruction}, the resulting honest statistical
rejection probability is at most $e^{-14}+2e^{-49}<8.32\times10^{-7}$
(before decoder failure), and every plotted operating point obeys
$2\sqrt{\bar q}+2\sqrt{C\max\{2e^{-t},e^{-u}\}}+2^{-r}+\epsPA/2<10^{-10}$.

\begin{table}[!htbp]
\centering\small\renewcommand{\arraystretch}{1.14}
\begin{tabular}{@{}p{0.29\linewidth}p{0.65\linewidth}@{}}
\toprule
Parameter & Value or design prescription\\\midrule
Optics & $V_A=2$; ideal heterodyne; $0.2$ dB/km\\
Block-length comparison & $n=10^7,10^8,10^9$; $\xi=0.01$\\
Noise comparison & $n=10^8$; $\xi=0,0.005,0.01,0.02$\\
Finite announcement & $\Delta_r=2^{-18}$, $J=2^{22}$, $r_{\max}=2^{16}$\\
Photon cutoff & $K=\lceil n(A_++B_+-2+0.01)\rceil$\\
Frame parameter & $o=K/n+0.1$, $\eta=o/(1+o)$\\
Error allocation & $\eps_R=5\times10^{-11}$, $\epsPA=5\times10^{-11}$, $r=36$\\
Analysis parameters & $t=\lceil\ln(8C/\eps_R^2)\rceil$, $u=\lceil\ln(48C/\eps_R^2)\rceil$\\
Distance grid & $0$--$120$ km in $1$ km steps, $0.1$ km refinement near transitions\\
Score coefficients & Tangent at $\Sigma_0$ ($\xi>0$) or $\Sigma_0+n^{-1/2}I_2$ ($\xi=0$); $h_{\mathrm{grid}}=10^{-12}$\\
Energy and score tails & $A_+\ge s_{A0}\kappa_+(49)$, $B_+\ge s_{B0}\kappa_+(49)$; $v=14$\\
\bottomrule
\end{tabular}
\caption{Parameters for the numerical illustrations. The coefficient bound
$C\ge\cDF$ is defined in~\eqref{eq:curve-tail-bounds}.}
\label{tab:curve-parameters}
\end{table}
\FloatBarrier

\section{Lean formalisation}\label{app:formalisation}

This appendix summarises the scope, software environment and verification
status of the accompanying Lean~4 formalisation, together with the
auxiliary statements left outside the checked finite-key endpoint. The
development checks the finite-key security and correctness bounds of
Theorem~\ref{thm:security} for any interior reference $g_*\in\mathcal G$
and any conservatively rounded tangent score as in
Appendix~\ref{app:score-coefficients}, under its explicit protocol and
parameter hypotheses. It retains the positive Holevo multiplier
$\kappa_{\mathrm H}$, proves conservative coefficient rounding, and
normalises the score and threshold exactly without a second rounding. The
formal statement covers arbitrary permitted whole-block CPTP attacks on
the full trace class, arbitrary complete separable complex Hilbert spaces
for Eve, and continuous measurement records.

Within the checked dependency chain, the formalisation closely mirrors
the structure and intermediate constructions of
Sections~\ref{sec:overview}--\ref{sec:proof-strategy} and
Appendices~\ref{app:holevo-score}--\ref{app:concentration}---including
the integral concavity proof, quantised eight-dimensional
reconciliation (fixing an explicit signed-permutation realisation of the
eight orthogonal matrices of Appendix~\ref{app:reconciliation}), midpoint
photon-cutoff bound, finite virtual twirl with
projected recovery, truncated $SU(2,2)$ dual frame, non-commuting thermal
filters and coherent recombination. In particular, the Gaussian component
estimates construct the optical approximation, and the same auxiliary
state on $(X,Y,E)$ supplies its mass, distance and marginal-domination
bounds; applying the actual good-branch classical postprocessing then
proves (rather than assumes) the operator entropy certificate and
finite-message leakage bound. The formal protocol models a measurable
decoder taking only $(X,\Mrec,S)$ as inputs, announces the
privacy-amplification seed only on acceptance, and retains both actual
final keys, the actual public--Eve marginal and all abort branches without
renormalising accepted states. Since actual and ideal abort blocks
coincide, this establishes~\eqref{eq:security-compact}
under~\eqref{eq:key-length-compact} together with
$\Prob[\mathrm{accept}\text{ and }K_A\ne K_B]\le2^{-r}$.

The public repository (\url{https://github.com/aleverrier/cvqkd}) provides
the principal endpoints
{\small\texttt{CVQKD.Main.\allowbreak finite\_key\_security}} and
{\small\texttt{CVQKD.Main.\allowbreak finite\_key\_security\_grid}}.
The development uses
Lean~4.33.1~\cite{Lean4}, Mathlib~\cite{Mathlib} and
\href{https://github.com/leanprover-community/physlib}{Physlib}
(pinned at commit
{\small\texttt{6a09b2d1761a0d4430083045a247eb121d8da260}},
incorporating Lean QuantumInfo~\cite{LeanQuantumInfo}). A fresh
warning-strict build and native Lean kernel replay cover all 448 project
modules in the endpoint closure together with the
{\small\texttt{CVQKD.Main}} entry-point module. Actual axiom audits over 8,741 project
declarations confirm that the compiled expression closure depends only on
the standard logical axioms \texttt{propext}, \texttt{Classical.choice}
and \texttt{Quot.sound}. Pinned third-party objects were imported; a
fresh source rebuild of those libraries and an independently implemented
kernel replay are not claimed, and correspondence with the manuscript
prose is a separate informal audit.

Several auxiliary statements remain outside the checked finite-key
endpoint: the general variational definition of $H_{\min}$ as an infimum
over trace-class operators (the Lean proof feeds the witnessed operator
inequality directly into leftover hashing); the complete asymptotic
limit of Appendix~\ref{app:scaling} (beyond polynomial growth of $\cDF$
and vanishing penalties per signal under explicit sequence hypotheses);
general Chernoff tail formulas; and certification of the numerical
illustrations and decoder-performance assumptions. None of these
obligations enters the direct finite-key operator proof.

\end{document}